\documentclass[10pt]{amsart}
\usepackage{amsfonts,amssymb,amscd,amsmath,enumerate,verbatim,calc}
\usepackage{mathrsfs}
\usepackage{accents}
\numberwithin{equation}{section}
\newtheorem{theorem}{Theorem}[section]
\newtheorem{corollary}[theorem]{Corollary}
\newtheorem{lemma}[theorem]{Lemma}
\newtheorem{proposition}[theorem]{Proposition}
\newtheorem{definition}[theorem]{Definition}

\newtheorem{example}[theorem]{Example}
\newtheorem{remark}[theorem]{Remark}

\begin{document}

	\author[Leila Nourmohammadifar and Esmaeil Peyghan]{L. Nourmohammadifar and E. Peyghan }
	\address{Department of Mathematics, Faculty of Science, Arak University,
		Arak, 38156-8-8349, Iran.}
	\email{l-nourmohammadifar@araku.ac.ir,\  e-peyghan@araku.ac.ir}

	\title[Semi-Symmetric Non-Metric Statistical Connections on Warped Products and GRW Spacetimes]
	{Semi-Symmetric Non-Metric Statistical Connections on Warped Products and GRW Spacetimes}

	

	



\begin{abstract}
	We introduce the semi-symmetric non-metric statistical (SSNS) connection
	on a statistical manifold, which preserves the statistical non-metricity
	and admits a dual connection of the same algebraic form. We derive its
	curvature, Ricci, and scalar curvature tensors and study a one-parameter
	family of \(\alpha\)-SSNS connections. Applications to warped products
	and generalized Robertson--Walker spacetimes are given, where the
	\(\alpha\)-perfect-fluid condition leads to a cosmological-constant-type
	equation of state. The constructions are illustrated by the statistical
	manifold of normal distributions and by a three-dimensional GRW
	statistical spacetime with spherical fiber \(S^2\).
\end{abstract}

	\maketitle


\section{Introduction}

	Semi-symmetric connections form an important class of affine
	connections in differential geometry. Their torsion tensors have
	a special algebraic structure determined by a \(1\)-form.
	A classical geometric interpretation of semi-symmetric torsion is
	given by the {Moscow displacement}, which describes motion
	along the streets of Moscow while maintaining a prescribed
	direction toward the Kremlin \cite{YanoKon1984}.
	
	The notion of a semi-symmetric connection was introduced by
	Friedmann and Schouten \cite{Friedmann1924}. A linear connection
	\(\bar{\nabla}\) on a smooth manifold \(\mathcal{M}\) is called
	semi-symmetric if its torsion tensor satisfies
	\begin{equation}\label{Semi}
		\bar{T}(X,Y)
		=
		\eta(Y)X-\eta(X)Y,
		\qquad \forall X,Y\in\mathfrak{X}(\mathcal{M}),
	\end{equation}
	where \(\eta\) is a \(1\)-form on \(\mathcal{M}\). If
	\(\mathcal{M}\) is endowed with a non-degenerate metric \(g\),
	the vector field \(\xi\) metrically dual to \(\eta\) is
	determined by \(\eta(X)=g(X,\xi)\). A semi-symmetric connection
	with \(\bar{\nabla}g=0\) is called a semi-symmetric metric
	connection. Hayden \cite{Hayden1932} introduced this class of
	connections, and Yano \cite{Yano1970} investigated their
	geometric properties and obtained their expression in terms of
	the Levi--Civita connection. The non-metric case, characterized
	by \(\bar{\nabla}g\neq0\), was later studied by Prvanovi\'{c}
	\cite{Prvanovic} and Andonie \cite{Andonie}.  The behavior of this connection on different geometric structures has
	been explored in many studies (see, e.g.,
	\cite{Baidya2025,Choudhary2025,Chaudhary2024,De2025,Yilmaz2025}).
	
	A natural framework for the study of non-metricity is provided by
	statistical geometry. With roots in information geometry, this
	theory links differential geometry to the geometric study of
	parametric statistical models. A statistical model
	\(S=\{p(x;\theta):\theta\in\Theta\}\) is naturally equipped with
	the Fisher information metric
	\begin{equation}\label{metric1}
		g_{ij}(\theta)
		=
		\mathbb{E}_{p}\!\left[
		\partial_i\ell_{\theta}\,
		\partial_j\ell_{\theta}
		\right],
	\end{equation}
	where \(\ell_{\theta}=\log p(x;\theta)\) and
	\(\partial_i=\frac{\partial}{\partial\theta^i}\). Affine connections
	associated with this metric describe additional geometric
	features of the statistical model. In particular, the
	exponential connection has coefficients
	\begin{equation}\label{connection}
		\Gamma_{ij,k}
		=
		g(\nabla_{\partial_i}\partial_j,\partial_k)
		=
		\mathbb{E}_{p}\!\left[
		(\partial_i\partial_j\ell_{\theta})
		\,\partial_k\ell_{\theta}
		\right].
	\end{equation}
	The systematic development of this geometric approach,
	together with the family of \(\alpha\)-connections and the
	duality between affine connections, is due to Amari and
	Nagaoka \cite{A, AmariNagaoka2000}.
	
	In the classical formulation, a statistical manifold is a
	triple \((\mathcal{M},g,\nabla)\), where \(g\) is a Riemannian
	metric and \(\nabla\) is a torsion-free affine connection such
	that \(\nabla g\) is totally symmetric. 
	The dual connection of \(\nabla\) with respect to \(g\) is
	denoted by \(\nabla^*\), and the Levi--Civita connection is
	the average of \(\nabla\) and \(\nabla^*\).
	Statistical manifolds and
	their curvature properties have been studied in various
	geometric contexts, including submanifold theory and
	conjugate Ricci-symmetry
	\cite{Furuhata,Min2015,OP,Opozda,Peyghan,PNI,PNII}.
	
	Warped products provide a natural construction for the study
	of manifolds whose metrics are determined by a base, a fiber
	and a positive warping function. Given pseudo-Riemannian
	manifolds \((M,g_M)\) and \((N,g_N)\), and a positive smooth
	function \(f\) on \(M\), the warped product \(M\times_fN\)
	is endowed with the metric
	$
	g=g_M+f^2g_N
	$
	\cite{BishopONeill1969,ONeill1983, PeyghanTwistedFinsler2013}. Their role in statistical
	geometry has been investigated by several authors. In
	particular, Todjihounde developed dualistic structures on
	warped product manifolds and obtained conditions under
	which warped products inherit statistical structures
	\cite{Todjihounde2006}. Aytimur and
	\"Ozg\"ur studied Einstein statistical warped product
	manifolds and derived related geometric conditions
	\cite{Aytimur2018}. These investigations provide a basis
	for the extension of the study of statistical connections
	to warped product spaces.
	
	An important Lorentzian class of warped products is formed
	by generalized Robertson--Walker (GRW) spacetimes. An
	\(n\)-dimensional GRW spacetime is a warped product
	\(\mathcal{M}=I\times_fN\) with metric
	$
	g=-dt^2+f^2(t)g_N,
	$
	where \(I\subset\mathbb{R}\) is an open interval,
	\((N,g_N)\) is an \((n-1)\)-dimensional Riemannian
	manifold, and \(f:I\to(0,\infty)\) is a smooth function.
	 They play an important role in
	Lorentzian geometry and mathematical relativity
	\cite{ONeill1983}. Their Ricci curvature is
	closely related to perfect-fluid geometries and
	quasi-Einstein structures. Mantica and Molinari studied
	curvature characterizations of GRW spacetimes and their
	relations with the Weyl tensor \cite{Mantica2017}.
	Semi-symmetric connections have also been considered in
	Lorentzian geometry and gravitational models
	\cite{Csillag2024,De2024}. These geometric developments
	provide motivation for investigating semi-symmetric
	connections on GRW statistical spacetimes.
	
	Semi-symmetric connections have also been studied in statistical
	geometry. The metric case, including the fundamental submanifold
	equations, was investigated in \cite{Kazemi2021}, while curvature
	properties and submanifold equations for the non-metric case were
	studied in \cite{Yildirim2022}. Both metric and non-metric
	semi-symmetric connections have been considered in the study
	of Ricci solitons on statistical Kenmotsu manifolds
	\cite{Kazemi2025}.
	
	Let \(\nabla\) be the statistical connection and \(\nabla^g\) the
	Levi-Civita connection of \(g\), and set
	\(K:=\nabla-\nabla^g\). The non-metric connection considered in
	\cite{Yildirim2022} is given by
	\[
	\bar{\nabla}_X Y
	=\nabla_X Y+\eta(Y)X-K_X Y
	=\nabla^g_X Y+\eta(Y)X.
	\]
	On the other hand, the metric semi-symmetric connection considered
	in \cite{Kazemi2025} has the form
	\[
	\bar{\nabla}_X Y
	=\nabla_X Y+\omega(Y)X-g(X,Y)W-K_X Y
	=\nabla^g_X Y+\omega(Y)X-g(X,Y)W,
	\]
	where \(\omega\) is a \(1\)-form and \(W\) is its metric-dual
	vector field. This connection is metric, that is,
	\(\bar{\nabla}g=0\). The corresponding connection obtained by
	omitting the \(W\)-term is non-metric, with
	\[
	(\bar{\nabla}_Xg)(Y,Z)
	=-\omega(Y)g(X,Z)-\omega(Z)g(X,Y).
	\]
	After identifying the two one-forms \(\eta=\omega\), this
	connection has the same form as the connection considered in
	\cite{Yildirim2022}. Thus, in these constructions, the term
	\(K_X Y\) cancels the contribution of the statistical difference
	tensor. In contrast, the connection introduced in this paper
	retains \(K\), preserves the non-metricity of the 
	statistical structure, and admits a natural duality relation
	with respect to the dual statistical connection.
	More precisely, on a statistical manifold
	\((\mathcal{M},g,\nabla)\), we introduce the connection
	\[
	\accentset{\circ}{\nabla}_XY
	=
	\nabla^g_XY+\eta(Y)X-g(X,Y)\xi+K_XY.
	\]
	This connection is semi-symmetric and satisfies
	\[
	\accentset{\circ}{\nabla}g=\nabla g.
	\]
	We call it the
	{semi-symmetric non-metric statistical (SSNS) connection}.
	Its dual connection with respect to \(g\), denoted by
	\(\accentset{\circ}{\nabla}^{*}\) and called the
	{dual SSNS connection}, has the same semi-symmetric
	torsion, whereas the corresponding non-metricity tensors are
	opposite:
	$
	\accentset{\circ}{\nabla}^{*}g
	=
	-\accentset{\circ}{\nabla}g.
	$
	The relation between the introduced connection and the
	classical Yano semi-symmetric metric connection
	\(\nabla^{\mathbf y}\) is 
	\[
	\accentset{\circ}{\nabla}
	=
	\nabla^{\mathbf y}+K,
	\qquad
	\accentset{\circ}{\nabla}^{*}
	=
	\nabla^{\mathbf y}-K.
	\]
	In particular, when \(K=0\), the introduced connection
	reduces to the Yano connection. This representation yields a one-parameter family
	\[\accentset{\circ}{\nabla}^{(\alpha)}
	=\frac{1+\alpha}{2}\accentset{\circ}{\nabla}
	+\frac{1-\alpha}{2}\accentset{\circ}{\nabla}^{*}
	=\nabla^{\mathbf y}+\alpha K,\ \ \ \ \ \alpha\in\mathbb{R}.\]
	All members share the same semi-symmetric torsion, have
	non-metricity \(\alpha\,\nabla g\). The values
	\(\alpha=1,-1,0\) give the SSNS connection, its dual, and the
	Yano connection, respectively. We derive curvature and Ricci
	formulas for this family and study the symmetry and conjugate
	Ricci-symmetry of the associated Ricci tensors.
	For warped products endowed with the \(\alpha\)-SSNS connection,
	we derive curvature and Ricci tensors separately according to
	whether \(\xi\) is tangent to the base or to the fiber. We
	describe their interaction with \(K\), the warping function,
	and torsion, and characterize conjugate Ricci-symmetry via the
	base and fiber Ricci tensors. This provides the framework for
	the subsequent GRW applications.
	
	Finally, we consider an \(n\)-dimensional GRW
	statistical spacetime \(\mathcal{M}=I\times_fN\) with
	timelike vector field \(\xi=\partial_t\). We obtain
	explicit expressions for the Ricci tensor of the
	\(\alpha\)-SSNS connection and show that the underlying
	statistical spacetime is conjugate Ricci-symmetric if
	and only if
	$
	\nu(t)f'(t)=0
	$
	and the statistical fiber is conjugate Ricci-symmetric.
	We further show that the \(\alpha\)-Einstein condition
	on the GRW spacetime implies the \(\alpha\)-Einstein
	condition on its fiber. In the context of the
	\(\alpha\)-perfect-fluid description, we prove that
	an \(\alpha\)-Einstein GRW spacetime that satisfies the
	corresponding gravitational field equations has an
	equation of state of cosmological-constant type,
	namely
	$
	p^{(\alpha)}=-\mu^{(\alpha)},
	$
	with constant energy density and pressure. We also
	classify the \(\alpha\)-Einstein conditions for
	exponential warping functions \(f(t)=e^{Ht}\) and
	constant \(\nu(t)=\nu_0\), and distinguish the cases
	\(H=0\), \(H=1\), and \(H\neq0,1\).
	
	The theoretical results are illustrated by two
	examples. The first is the statistical manifold of
	normal distributions. The second is a three-dimensional GRW
	statistical spacetime with spherical fiber \(S^2\).

\section{Preliminaries}

Let \(\mathcal{M}\) be an \(n\)-dimensional smooth manifold and let
\((U,x^i)\), \(i=1,\dots,n\), be a local chart around a point
\(x\in U\). The coordinate vector fields
\(\frac{\partial}{\partial x^i}|_x\) form a frame of \(T_x\mathcal{M}\).
Let \(g\) and \(\nabla\) be a pseudo-Riemannian metric and a linear
connection on \(\mathcal{M}\), respectively. The connection
\(\nabla^{*}\) dual to \(\nabla\) with respect to \(g\) is defined by
\begin{align}\label{L1}
	Xg(Y,Z)
	=
	g(\nabla_X Y,Z)+g(Y,\nabla^{*}_X Z),
	\qquad \forall X,Y,Z\in\mathfrak{X}(\mathcal{M}).
\end{align}
The triple \((\mathcal{M},g,\nabla)\) is called a
{statistical manifold} \cite{A} if the torsion
tensor of \(\nabla\) vanishes and the cubic tensor
\(\mathcal{C}=\nabla g\) is totally symmetric, i.e., the Codazzi
equations
\begin{align}\label{metric}
	(\nabla_X g)(Y,Z)
	=
	(\nabla_Y g)(X,Z)
	=
	(\nabla_Z g)(Y,X),
	\qquad \forall X,Y,Z\in\mathfrak{X}(\mathcal{M}),
\end{align}
hold, where
\begin{align}\label{SL1}
(\nabla_X g)(Y,Z)
=
Xg(Y,Z)-g(\nabla_XY,Z)-g(Y,\nabla_XZ).
\end{align}
In local coordinates, the equations \(\mathcal{C}=\nabla g\) take the
form
\begin{align*}
	\mathcal{C}_{ijk}
	=
	\partial_k g_{ij}
	-
	\Gamma^{h}_{ik}g_{jh}
	-
	\Gamma^{h}_{jk}g_{ih},
	\qquad
	\mathcal{C}_{ijk}=\mathcal{C}_{jik}=\mathcal{C}_{kij},
\end{align*}
where \(\partial_i=\frac{\partial}{\partial x^i}\) and
\(\Gamma^{i}_{jk}\) denote the Christoffel symbols of the statistical
connection \(\nabla\) (see also \cite{AmariNagaoka2000}).
If \((g,\nabla)\) is a statistical structure, then so is
\((g,\nabla^{*})\) on \(\mathcal{M}\). It is well known that if
\(\nabla g\) vanishes, the statistical connection \(\nabla\) reduces to
the Levi--Civita connection \(\nabla^{g}\), moreover,
\(\nabla^{g}=\tfrac12(\nabla+\nabla^{*})\).

Define the \((1,2)\)-tensor field \(K\) on \(\mathcal{M}\) by
\begin{align}\label{AAM1}
	K_XY=\nabla_XY-\nabla^{g}_XY,
\end{align}
for all \(X,Y\in\mathfrak{X}(\mathcal{M})\).
In local coordinates, this reads
$
K^{k}_{ij}
=
\Gamma^{k}_{ij}
-
\widehat\Gamma^{k}_{ij},
$
where \(\Gamma^{k}_{ij}\) are the Christoffel symbols of \(\nabla\). It is easy to see that
\(K\) satisfies
\begin{align}\label{A3}
	K_XY=K_YX,
	\qquad
	g(K_XY,Z)=g(Y,K_XZ).
\end{align}
Conversely, any pseudo-Riemannian manifold \((\mathcal{M},g)\)
induces a statistical structure \((g,\nabla)\) by setting
\(\nabla=\nabla^{g}+K\), where \(K\) satisfies \eqref{A3}.

For the curvature tensors \(R\) and \(R^{*}\) of \(\nabla\) and
\(\nabla^{*}\), respectively, the following formulas hold
\cite{Nomizu1994}:
\begin{align*}
	&R(X,Y)Z
	=
	{R}^{g}(X,Y)Z
	+
	(\nabla^{g}_XK)(Y,Z)
	-
	(\nabla^{g}_YK)(X,Z)
	+
	[K_X,K_Y]Z,\\
	&R^{*}(X,Y)Z
	=
	{R}^{g}(X,Y)Z
	-
	(\nabla^{g}_XK)(Y,Z)
	+
	(\nabla^{g}_YK)(X,Z)
	+
	[K_X,K_Y]Z,
\end{align*}
where \([K_X,K_Y]=K_XK_Y-K_YK_X\). The Ricci tensors
\(\operatorname{Ric}\) and \(\operatorname{Ric}^{*}\) of the
connections \(\nabla\) and \(\nabla^{*}\) are given by \cite{OP}:
\begin{align}
	\operatorname{Ric}(Y,Z)
	&=
	\operatorname{Ric}^{g}(Y,Z)
	+
	(\operatorname{div}^{g}K)(Y,Z)
	-
	(\nabla^{g}_Y\tau)Z
	+
	\tau(K_YZ)
	-
	g(K_Y,K_Z),\label{LM1}\\
	\operatorname{Ric}^{*}(Y,Z)
	&=
	\operatorname{Ric}^{g}(Y,Z)
	-
	(\operatorname{div}^{g}K)(Y,Z)
	+
	(\nabla^{g}_Y\tau)Z
	+
	\tau(K_YZ)
	-
	g(K_Y,K_Z),\label{LM2}
\end{align}
where \(\tau(X)=\operatorname{tr}(K_X)\), and
\(\operatorname{Ric}^{g}\) denotes the Ricci tensor of
\(\mathcal{M}\) with respect to the Levi--Civita connection
\(\nabla^{g}\), for any \(Y,Z\in\mathfrak{X}(\mathcal{M})\).

A statistical manifold \((\mathcal{M},g,\nabla)\) is called
{conjugate Ricci-symmetric} \cite{Min2015} if
\[
\operatorname{Ric}(Y,Z)=\operatorname{Ric}^{*}(Y,Z),
\qquad \forall Y,Z\in\mathfrak{X}(\mathcal{M}).
\]

\begin{proposition}\cite{OP}\label{Leila78}
	Let \((g,\nabla)\) be a statistical structure on a manifold
	\(\mathcal{M}\). If \((\mathcal{M},g,\nabla)\) is conjugate
	Ricci-symmetric, then:
	\begin{enumerate}
		\item the Ricci tensors \(\operatorname{Ric}\) and
		\(\operatorname{Ric}^{*}\) are symmetric;
		\item \(\nabla^{g}\tau
		=
		\operatorname{div}^{\nabla^{g}}K\).
	\end{enumerate}
\end{proposition}

\section{A Semi-Symmetric Non-Metric Statistical (SSNS) Connection}

In this section, we introduce a new semi-symmetric non-metric connection on a statistical manifold.
The proposed connection preserves the statistical non-metricity tensor and admits a dual connection of the same algebraic form.
We investigate its torsion, non-metricity, and its relation with the classical Yano semi-symmetric metric connection.
	
Let \(\eta\) be the \(1\)-form associated with a vector field
\(\xi\in\mathfrak{X}(\mathcal{M})\), that is,
\[
\eta(X)=g(X,\xi),\qquad X\in\mathfrak{X}(\mathcal{M}).
\]
\begin{definition}\label{L2}
	Let \((\mathcal{M},g,\nabla)\) be a statistical manifold.
	The linear connection \(\accentset{\circ}{\nabla}\) on \(\mathcal{M}\)
	is defined by
	\begin{equation*}
		\accentset{\circ}{\nabla}_X Y
		=
		\nabla_XY+\eta(Y)X-g(X,Y)\xi .
	\end{equation*}
\end{definition}
The dual connection $\accentset{\circ}{\nabla}^{*}$ of
$\accentset{\circ}{\nabla}$ with respect to $g$ is determined by
\[
Xg(Y,Z)
=
g(\accentset{\circ}{\nabla}_X Y,Z)
+
g(Y,\accentset{\circ}{\nabla}^{*}_X Z).
\]
Using \eqref{L1} and  Definition \ref{L2}, we obtain
\[
\accentset{\circ}{\nabla}^{*}_X Y
=
\nabla^{*}_X Y+\eta(Y)X-g(X,Y)\xi .
\]
Applying the above equations in (\ref{Semi}), we obtain the following lemma.
\begin{lemma}
	The torsion tensors $\accentset{\circ}{T}$ and $\accentset{\circ}{T}^{*}$
	of $\accentset{\circ}{\nabla}$ and $\accentset{\circ}{\nabla}^{*}$ are given by
	\[
	\accentset{\circ}{T}(X,Y)
	=
	\accentset{\circ}{T}^{*}(X,Y)
	=
	\eta(Y)X-\eta(X)Y .
	\]
	Hence, both $\accentset{\circ}{\nabla}$ and $\accentset{\circ}{\nabla}^{*}$
	are semi-symmetric connections.
\end{lemma}
Moreover, the introduced connection inherits the non-metricity of the
statistical connection, namely,
\[
(\accentset{\circ}{\nabla}_Xg)(Y,Z)
=
(\nabla_Xg)(Y,Z)
=
-(\accentset{\circ}{\nabla}^{*}_Xg)(Y,Z).
\]
This follows directly from (\ref{SL1}) and Definition \ref{L2}.

Since $\accentset{\circ}{\nabla}$ is both semi-symmetric and non-metric, throughout this paper we shall refer to the connection $\accentset{\circ}{\nabla}$ defined by Definition~\ref{L2} as the \emph{SSNS connection} (semi-symmetric non-metric statistical connection), and to its dual connection $\accentset{\circ}{\nabla}^{*}$ as the \emph{dual SSNS connection}.

Recall that the classical semi-symmetric metric connection, known as the
Yano connection $\nabla^{\mathbf y}$, was introduced by Yano \cite{Yano1970}
and is defined on a Riemannian manifold by
\begin{equation}\label{L3}
	\nabla^{\mathbf y}_XY
	=
	\nabla^g_XY+\eta(Y)X-g(X,Y)\xi .
\end{equation}
By the definition of the difference tensor $K$ in (\ref{AAM1}),
the SSNS connections $\accentset{\circ}{\nabla}$ and
$\accentset{\circ}{\nabla}^{*}$ can be expressed as
\begin{align}\label{LLL1}
\accentset{\circ}{\nabla}
=
\nabla^{\mathbf y}+K,
\qquad
\accentset{\circ}{\nabla}^{*}
=
\nabla^{\mathbf y}-K .
\end{align}
Consequently, the following relations hold:
\[
\accentset{\circ}{\nabla}
-
\accentset{\circ}{\nabla}^{*}
=
2K,
\qquad
\accentset{\circ}{\nabla}
+
\accentset{\circ}{\nabla}^{*}
=
2\nabla^{\mathbf y}.
\]
Moreover, the torsion tensor of the SSNS connection coincides with
that of the Yano connection, i.e., $$\accentset{\circ}{T}=T^{\mathbf y}.$$

Let $(\mathcal{M},g,\nabla)$ be a statistical manifold endowed with the
SSNS connection $\accentset{\circ}{\nabla}$ and its dual
$\accentset{\circ}{\nabla}^{*}$. Writing $\xi=\xi^k\partial_k$ and
using $\eta_i=g_{ij}\xi^j$, the above relations in local form reduce to
\begin{align}\label{local}
	\begin{cases}
		\accentset{\circ}{\Gamma}^k_{ij}
		=
		\Gamma^k_{ij}+\eta_j\delta^k_i-g_{ij}\xi^k,\ \ \ \ \ \ \ \ \ 
		\accentset{\circ}{\Gamma}^{*k}_{\ ij}
		=
		\Gamma^{*k}_{\ ij}+\eta_j\delta^k_i-g_{ij}\xi^k,\\[1mm]
		(\accentset{\circ}{\nabla}_k g)_{ij}
		=
		(\nabla_k g)_{ij}
		=
		\mathcal{C}_{ijk},
		\qquad
	\ \	(\accentset{\circ}{\nabla}^{*}_k g)_{ij}
		=
		(\nabla^{*}_k g)_{ij}
		=
		-\mathcal{C}_{ijk},\\[1mm]
		\accentset{\circ}{T}^k_{ij}
		=
		\accentset{\circ}{T}^{*k}_{\ ij}
		=
		\eta_j\delta^k_i-\eta_i\delta^k_j,\qquad \ \ \ \	\accentset{\circ}{\Gamma}^k_{ij}=\Gamma^{\mathbf yk}_{\ ij}+K^k_{ij},
	\end{cases}
\end{align}
where $\Gamma^{\mathbf yk}_{\ ij}=\widehat\Gamma^k_{ij}+\eta_j\delta^k_i-g_{ij}\xi^k,$ are the components of the Yano connection $\nabla^{\mathbf y}$. 
\begin{example}\label{ex1}
	Let $\mathcal{M}$ be the statistical manifold of normal
	distribution
	\[
	\mathcal{M}
	=
	\left\{
	p(x;\mu,\sigma)
	=
	\frac{1}{\sqrt{2\pi}\,\sigma}
	\exp\!\left(-\frac{(x-\mu)^2}{2\sigma^2}\right)
	\ \middle|\
	\mu\in\mathbb{R},\ \sigma>0
	\right\},
	\]
	with coordinates $(x^1,x^2)=(\mu,\sigma)$. Using (\ref{metric1}), the Fisher information
	metric is given by
	\[
	g
	=
	\begin{pmatrix}
	\frac{	1}{\sigma^2} & 0\\
		0 & \frac{2}{\sigma^2}
	\end{pmatrix}.
	\]
	The Levi--Civita connection $\widehat{\nabla}$ of $g$ has non-zero
	coefficients
	\[
	\widehat{\Gamma}^\mu_{\mu\sigma}=\widehat{\Gamma}^\mu_{\sigma\mu}=-\frac{1}{\sigma},
	\qquad
	\widehat{\Gamma}^\sigma_{\mu\mu}=\frac{1}{2\sigma},
	\qquad
	\widehat{\Gamma}^\sigma_{\sigma\sigma}=-\frac{1}{\sigma}.
	\]
	From (\ref{connection}), the non-zero coefficients of the statistical connection $\nabla$ are determined by
	\[
	\Gamma^\mu_{\mu\sigma}=\Gamma^\mu_{\sigma\mu}=-\frac{2}{\sigma},
	\qquad
	\Gamma^\sigma_{\sigma\sigma}=-\frac{3}{\sigma}.
	\]
	The difference tensor $K$ has non-zero
	components
	\[
	K^\mu_{\mu\sigma}=K^\mu_{\sigma\mu}=-\frac{1}{\sigma},
	\qquad
	K^\sigma_{\mu\mu}=-\frac{1}{2\sigma},
	\qquad
	K^\sigma_{\sigma\sigma}=-\frac{2}{\sigma}.
	\]
	The cubic tensor $\mathcal{C}=\nabla g$ has non-zero components
	\[
	\mathcal{C}_{\mu\mu\sigma}=\mathcal{C}_{\mu\sigma\mu}=\mathcal{C}_{\sigma\mu\mu}=\frac{2}{\sigma^3},
	\qquad
	\mathcal{C}_{\sigma\sigma\sigma}=\frac{8}{\sigma^3},
	\]
	which are totally symmetric in their indices. Hence
	$(\mathcal{M},g,\nabla)$ is a statistical manifold.
	Choose the vector field $\xi=\partial_\mu$, so that
	$
	\eta_\mu=\frac{1}{\sigma^2}$ and $
	\eta_\sigma=0.
	$
	According to (\ref{local}), the non-zero coefficients of the SSNS connection $\accentset{\circ}{\nabla}$ satisfy
	\begin{equation*}
		\accentset{\circ}{\Gamma}^\mu_{\mu\sigma}
		=
		\accentset{\circ}{\Gamma}^\mu_{\sigma\mu}
		=
		-\frac{2}{\sigma},
		\qquad
		\accentset{\circ}{\Gamma}^\mu_{\sigma\sigma}
		=
		-\frac{2}{\sigma^2},
		\qquad
		\accentset{\circ}{\Gamma}^\sigma_{\sigma\mu}
		=
		\frac{1}{\sigma^2},
		\qquad
		\accentset{\circ}{\Gamma}^\sigma_{\sigma\sigma}
		=
		-\frac{3}{\sigma}.
	\end{equation*}
	A direct computation determines the non-zero coefficients of the dual connection $\accentset{\circ}{\nabla}^{*}:$
	\begin{equation*}
		\accentset{\circ}{\Gamma}^{*\mu}_{\ \sigma\sigma}
		=
		-\frac{2}{\sigma^2},
		\qquad
		\accentset{\circ}{\Gamma}^{*\sigma}_{\ \mu\mu}
		=
		\frac{1}{\sigma},
		\qquad
		\accentset{\circ}{\Gamma}^{*\sigma}_{\ \sigma\mu}
		=
		\frac{1}{\sigma^2},
		\qquad
		\accentset{\circ}{\Gamma}^{*\sigma}_{\ \sigma\sigma}
		=
		\frac{1}{\sigma}.
	\end{equation*}
	The non-zero components of the Yano connection $\nabla^{\mathbf y}$ are
	\[
	\Gamma^{\mathbf y\mu}_{\ \mu\sigma}=\Gamma^{\mathbf y\mu}_{\ \sigma\mu}=-\tfrac{1}{\sigma},\quad
	\Gamma^{\mathbf y\mu}_{\ \sigma\sigma}=-\tfrac{2}{\sigma^2},\quad
	\Gamma^{\mathbf y\sigma}_{\ \mu\mu}=\tfrac{1}{2\sigma},\quad
	\Gamma^{\mathbf y\sigma}_{\ \sigma\mu}=\tfrac{1}{\sigma^2},\quad
	\Gamma^{\mathbf y\sigma}_{\ \sigma\sigma}=-\tfrac{1}{\sigma}.
	\]
	The only non-zero components of  the torsion tensor of $\accentset{\circ}{\nabla}$, $\accentset{\circ}{\nabla}^{*}$ and $\nabla^{\mathbf y}$ are
	\[
	\accentset{\circ}{T}^\sigma_{\mu\sigma}=\accentset{\circ}{T}^{*\sigma}_{\ \mu\sigma}=\accentset{\circ}{T}^{\mathbf y\sigma}_{\ \mu\sigma}=-\frac{1}{\sigma^2},
	\qquad
	\accentset{\circ}{T}^\sigma_{\sigma\mu}=\accentset{\circ}{T}^{*\sigma}_{\ \sigma\mu}=\accentset{\circ}{T}^{\mathbf y\sigma}_{\ \sigma\mu}=\frac{1}{\sigma^2}.
	\]
	Comparing the coefficients, we verify that the average of
	$\accentset{\circ}{\nabla}$ and $\accentset{\circ}{\nabla}^{*}$ is the Yano
	connection $\nabla^{\mathbf y}$.
\end{example}
	\section{Curvature and Ricci tensors of the SSNS connections}
Let $(\mathcal{M},g,\nabla)$ be an $n$-dimensional statistical manifold, and let
$\accentset{\circ}{\nabla}$ be the SSNS connection.
The curvature tensor of the SSNS connection $\accentset{\circ}{\nabla}$ is defined by
\begin{equation}\label{Leila30}
	\accentset{\circ}{R}(X,Y)Z
	=
	\accentset{\circ}{\nabla}_X\accentset{\circ}{\nabla}_Y Z
	-
	\accentset{\circ}{\nabla}_Y\accentset{\circ}{\nabla}_X Z
	-
	\accentset{\circ}{\nabla}_{[X,Y]} Z,
\end{equation}
for all $X,Y,Z\in\mathfrak{X}(\mathcal{M})$.
Using Definition~\ref{L2} in (\ref{Leila30}), we obtain
\begin{align}
	&\accentset{\circ} R(X,Y)Z
	=	R(X,Y)Z +\eta(K_{Y}Z)X-\eta(K_{X}Z)Y -g(Y,Z)K_{X}\xi+g(X,Z)K_{Y}\xi\label{LL1}
\\
&\ \ \ \ \ \ \ \ \ \ \ \ \ \ \ \ \ 
-\pi(Y,Z)X
+\pi(X,Z)Y
-g(Y,Z)A X
+g(X,Z)A Y,\nonumber
\end{align}
	where $\pi$ is the $(0,2)$-tensor field defined by
\[
\pi(X,Y)
=
(\nabla^{g}_{X}\eta)(Y)
-\eta(X)\eta(Y)
+\frac{1}{2}\,\eta(\xi)\,g(X,Y),
\]
and $A$ is the $(1,1)$-tensor field associated with $\pi$, i.e.,
$
g(A X,Y)=\pi(X,Y).
$
Similarly, let $\accentset{\circ}{R}^{*}$ denotes the curvature tensor of the dual SSNS connection $\accentset{\circ}{\nabla}^{*}$, it follows
\begin{align}\label{S2}
		&\accentset{\circ} R^*(X,Y)Z
	=	R^*(X,Y)Z -\eta(K_{Y}Z)X+\eta(K_{X}Z)Y +g(Y,Z)K_{X}\xi-g(X,Z)K_{Y}\xi\\
	&\ \ \ \ \ \ \ \ \ \ \ \ \ \ \ \ \ -\pi(Y,Z)X
	+\pi(X,Z)Y
	-g(Y,Z)A X
	+g(X,Z)A Y.\nonumber
\end{align}

Let $R^{\mathbf y}$ denote the curvature tensor of the Yano connection $\nabla^{\mathbf y}$ defined by \eqref{L3}. Then, by \cite{Yano1970}, we have
\begin{align}\label{S4}
{R}^{\mathbf{y}}(X,Y)Z
=
R^{g}(X,Y)Z	-\pi(Y,Z)X
+\pi(X,Z)Y
-g(Y,Z)A X
+g(X,Z)A Y.
\end{align}
The following lemma follows immediately from (\ref{LL1}), (\ref{S2}),
and (\ref{S4}).
\begin{lemma}\label{S3}
	Let $(\mathcal M,g,\nabla)$ be a statistical manifold endowed with the
	SSNS connection $\accentset{\circ}{\nabla}$ and its dual
	$\accentset{\circ}{\nabla}^{*}$. 
Then the curvature tensors of $\accentset{\circ}{\nabla}$ and
$\accentset{\circ}{\nabla}^{*}$ are given by
	\begin{align*}
	\accentset{\circ} R(X,Y)Z
		={}& 	R(X,Y)Z +R^\mathbf{y}(X,Y)Z -	R^{g}(X,Y)Z\\
		&+\eta(K_{Y}Z)X-\eta(K_{X}Z)Y -g(Y,Z)K_{X}\xi+g(X,Z)K_{Y}\xi,\nonumber
		\\
		\accentset{\circ} R^*(X,Y)Z
		={}& 	R^*(X,Y)Z +R^\mathbf{y}(X,Y)Z -	R^{g}(X,Y)Z\\
		&-\eta(K_{Y}Z)X+\eta(K_{X}Z)Y +g(Y,Z)K_{X}\xi-g(X,Z)K_{Y}\xi,
	\end{align*}
	for all $X,Y,Z\in\mathfrak{X}(\mathcal M)$.
	\end{lemma}
\begin{theorem} \label{th11}	
		The curvature tensors of the SSNS connection and its dual connection
		satisfy the following identities:
	\[
	{
		\begin{aligned}
			\accentset{\circ}{R}(X,Y)Z - \accentset{\circ}{R}^*(X,Y)Z
			&= 2\Big[ ({\nabla}^\mathbf{y}_X K)(Y,Z) - ({\nabla}^\mathbf{y}_Y K)(X,Z) 	+K(T^{\mathbf{y}}(X,Y),Z)\Big], \\
			\accentset{\circ}{R}(X,Y)Z + \accentset{\circ}{R}^*(X,Y)Z
			&= 2({R}^\mathbf{y}(X,Y)Z + [K_X,K_Y]Z).
		\end{aligned}
	}
	\]
\end{theorem}
\begin{proof}
Applying (\ref{LLL1}) in (\ref{Leila30}), it follows
\begin{align*}
	\accentset{\circ}{R}(X,Y)Z
	&= {R}^\mathbf{y}(X,Y)Z + ({\nabla}^\mathbf{y}_X K)(Y,Z) - ({\nabla}^\mathbf{y}_Y K)(X,Z) 
	+K(T^{\mathbf{y}}(X,Y),Z) +[K_X,K_Y]Z.
\end{align*}
In the same way, we obtain
\begin{align*}
	\accentset{\circ}{R}^*(X,Y)Z
	&={R}^\mathbf{y}(X,Y)Z - ({\nabla}^\mathbf{y}_X K)(Y,Z) + ({\nabla}^\mathbf{y}_Y K)(X,Z) 
	-	K(T^{\mathbf{y}}(X,Y),Z) +[K_X,K_Y]Z.
\end{align*}
Subtracting the second equation from the first one, we obtain the
first identity. Moreover, adding these two equations gives the second
identity, which completes the proof.
\end{proof}	

Fix a point $x\in \mathcal{M}$ and let
$\{e_1,\ldots,e_n\}$ be a local pseudo-orthonormal frame defined in a
neighborhood of $x$, where
$g(e_i,e_j)=\varepsilon_i\delta_{ij}$ and
$\varepsilon_i=\pm1$.
Whenever necessary, we choose the frame to be normal at $x$, namely,
$\nabla^g_{e_i}e_j(x)=0$ for all $i,j$.
The Ricci tensor of the SSNS connection $\accentset{\circ}{\nabla}$ is defined by
\[
\accentset{\circ}{\operatorname{Ric}}(Y,Z)
=
\sum_{i=1}^{n}\varepsilon_i\,
g\bigl(\accentset{\circ}{R}(e_i,Y)Z,e_i\bigr),
\]
for all $Y,Z\in\mathfrak{X}(\mathcal{M})$.
Similarly, the Ricci tensors
$\accentset{\circ}{\operatorname{Ric}}^{*}$,
${\operatorname{Ric}}^{\mathbf y}$, and
${\operatorname{Ric}}^{g}$
corresponding to the connections
$\accentset{\circ}{\nabla}^{*}$,
$\nabla^{\mathbf y}$, and
$\nabla^{g}$, respectively, are defined analogously.

Contracting the curvature identities obtained in \eqref{S4} and Lemma \ref{S3} with respect to the metric $g$, we obtain the following theorem.
\begin{theorem}\label{th1}
	Let $(\mathcal{M},g,\nabla)$ be a statistical manifold endowed with the SSNS connection $\accentset{\circ}{\nabla}$ and its dual
connection $\accentset{\circ}{\nabla}^{*}$.
Then the Ricci tensors satisfy the following identities:
		\begin{align*}
			&	{\operatorname{Ric}}^\mathbf{y}(Y,Z)={}
				\operatorname{Ric}^{g}(Y,Z)
				-(n-2)(\nabla^g_Y\eta)(Z)
				+(n-2)\eta(Y)\eta(Z)
				\\
			&	\ \ \ \ \ \ \ \ \ \ \ \ \ \ \
				-
				\left(
							(n-2)\,	g(\xi,\xi)
				+\operatorname{div}^{g}\xi
				\right)
				g(Y,Z),\\
		&\accentset{\circ}{\operatorname{Ric}}(Y,Z)
		={\operatorname{Ric}}^\mathbf{y}(Y,Z)+
			\operatorname{Ric}(Y,Z)	-	\operatorname{Ric}^{g}(Y,Z)-g(Y,Z)
		\tau(\xi)
		+n
		\eta(K_YZ),\\
&
		\accentset{\circ}{\operatorname{Ric}}^{*}(Y,Z)
		={\operatorname{Ric}}^\mathbf{y}(Y,Z)
		+		\operatorname{Ric}^*(Y,Z)-	\operatorname{Ric}^{g}(Y,Z)
				+g(Y,Z)\tau(\xi)
		-
		n\,\eta(K_YZ).
	\end{align*}
\end{theorem}
According to (\ref{LM1}), (\ref{LM2}) and the above theorem, we conclude:
\begin{corollary}\label{L6}
Under the assumptions of the previous theorem, the Ricci tensors satisfy
	\[
	\begin{aligned}
\accentset{\circ}{\operatorname{Ric}}(Y,Z)
		+
	\accentset{\circ}{\operatorname{Ric}}^{*}(Y,Z)
		={}&
		2({\operatorname{Ric}}^\mathbf{y}(Y,Z)
			+\tau(K_YZ)
		-
		g(K_Y,K_Z)),
	\\
		\accentset{\circ}{\operatorname{Ric}}(Y,Z)
		-
		\accentset{\circ}{\operatorname{Ric}}^{*}(Y,Z)
		={}&{\operatorname{Ric}}(Y,Z)
		-
		{\operatorname{Ric}}^{*}(Y,Z)-
		2(
				g(Y,Z)\tau(\xi)
				-n\,\eta(K_YZ)).
					\end{aligned}
	\]
\end{corollary}
\begin{corollary}
	Let $(\mathcal{M},g,\nabla)$ be a statistical manifold  endowed with the SSNS connection $\accentset{\circ}{\nabla}$ and its dual
connection $\accentset{\circ}{\nabla}^{*}$. If $\mathcal{M}$ is {conjugate Ricci-symmetric} with respect to the connection $\nabla$, then 
\begin{align*}
	\accentset{\circ}{\operatorname{Ric}}(Y,Z)-\accentset{\circ}{\operatorname{Ric}}(Z,Y)=	\accentset{\circ}{\operatorname{Ric}^*}(Y,Z)-\accentset{\circ}{\operatorname{Ric}^*}(Z,Y)=-(n-2)d\eta(Y,Z).
\end{align*}
Moreover,  the  Ricci tensors 	$\accentset{\circ}{\operatorname{Ric}}$ and $\accentset{\circ}{\operatorname{Ric}^*}$ are symmetric if $\eta$ is closed.
\end{corollary}
\begin{proof}
	Using Theorem \ref{th1}, and the fact that ${\operatorname{Ric}}^\mathbf{y}(Y,Z)-{\operatorname{Ric}}^\mathbf{y}(Z,Y)=-(n-2)d\eta(Y,Z)$, we obtain
	\begin{align}\label{Q1}
		\accentset{\circ}{\operatorname{Ric}}(Y,Z)-\accentset{\circ}{\operatorname{Ric}}(Z,Y)={}&\operatorname{Ric}(Y,Z)-\operatorname{Ric}(Z,Y)-(n-2)d\eta(Y,Z),
	\end{align}
	and
	\begin{align}\label{Q2}
		\accentset{\circ}{\operatorname{Ric}^*}(Y,Z)-\accentset{\circ}{\operatorname{Ric}^*}(Z,Y)={}&\operatorname{Ric}^*(Y,Z)-\operatorname{Ric}^*(Z,Y)-(n-2)d\eta(Y,Z).
	\end{align}
	Applying Proposition \ref{Leila78} in the above equation, we find the assertion.
\end{proof}

Following the approach of Opozda \cite{Opozda}, we take the $g$-trace in the identities of Corollary~\ref{L6}. This yields the following scalar curvature formulas.
\begin{proposition}
	Let $(\mathcal{M},g,\nabla)$ be an $n$-dimensional statistical manifold endowed with the semi-symmetric metric connection $\nabla^{\mathbf y}$ and the SSNS connections $\accentset{\circ}{\nabla}$ and $\accentset{\circ}{\nabla}^{*}$.
	Then their scalar curvatures satisfy
	\[
	\accentset{\circ}{r}
	=
	\accentset{\circ}{r}^{*}
	=
	r^{\mathbf y}
	+|E|^{2}
	-|K|^{2},
	\]
	where
	$
E=\operatorname{tr}_g K.
	$
	Moreover, the scalar curvature of the Yano connection is given by
	\[
		r^{\mathbf y}
	=
	r^{g}
	-(n-1)\left(
	2\,\operatorname{div}^{g}\xi
	+
	(n-2)\,g(\xi,\xi)
	\right).
		\]
\end{proposition}
\begin{example}
	We consider Example~\ref{ex1}. A direct
	computation shows that the non-zero components of the curvature of the
	Yano, SSNS, and dual connections satisfy
	\[
	\begin{aligned}
		&	R^{\mathbf y}(\partial_\mu,\partial_\sigma)\partial_\mu
		=\tfrac{1}{2\sigma^2}\partial_\sigma,
		\ \	\ \ \ 
		R^{\mathbf y}(\partial_\mu,\partial_\sigma)\partial_\sigma
		=-\tfrac{1}{\sigma^2}\partial_\mu,\\[1mm]
		&\accentset{\circ}{R}(\partial_\mu,\partial_\sigma)\partial_\mu
		=-\tfrac{2}{\sigma^3}\partial_\mu,
		\ \ \ \ \ \ 
		\accentset{\circ}{R}(\partial_\mu,\partial_\sigma)\partial_\sigma
		=\tfrac{2}{\sigma^3}\partial_\sigma,\\[1mm]
		&\accentset{\circ}{R}^{*}(\partial_\mu,\partial_\sigma)\partial_\mu
		=\tfrac{2}{\sigma^3}\partial_\mu,\ \ \ \ \ \ 
		\accentset{\circ}{R}^{*}(\partial_\mu,\partial_\sigma)\partial_\sigma
		=-\tfrac{2}{\sigma^3}\partial_\sigma,
	\end{aligned}
	\]
the remaining components being determined by the antisymmetry
of the curvature tensor in its first two arguments. We obtain
	\[
	\operatorname{Ric}^{\mathbf y}=-\tfrac12 g,
	\qquad
	\accentset{\circ}{\operatorname{Ric}}({\partial_\mu,\partial_\mu})=\accentset{\circ}{\operatorname{Ric}}({\partial_\sigma,\partial_\sigma})=0,
	\quad
	\accentset{\circ}{\operatorname{Ric}}({\partial_\mu,\partial_\sigma})=\accentset{\circ}{\operatorname{Ric}}({\partial_\sigma,\partial_\mu})=-\tfrac{2}{\sigma^3},
	\]
	and $\accentset{\circ}{\operatorname{Ric}}^{*}=-\accentset{\circ}{\operatorname{Ric}}$. These relations give
	\[
	r^{\mathbf y}=-1,
	\qquad
	\accentset{\circ}{r}=\accentset{\circ}{r}^{*}=0.
	\]
	Moreover, the statistical and dual statistical connections are flat:
$
	R=R^{*}=0.
	$
	Thus
	$\operatorname{Ric}=\operatorname{Ric}^{*}=0.
	$
	Since $n=2$, $\operatorname{Ric}^{g}=-\tfrac12g$ and
	$\operatorname{div}^{g}\xi=0$, the first identity of
	Theorem~\ref{th1} gives
$
	\operatorname{Ric}^{\mathbf y}=\operatorname{Ric}^{g}=-\tfrac12g.
	$
	The trace one-form $\tau(\partial_i)=\sum_k K^k_{ik}$ has components
	$\tau(\partial_\mu)=0$, $\tau(\partial_\sigma)=-\frac{3}{\sigma}$, so $\tau(\xi)=0$. The second and third identities
	of Theorem~\ref{th1} reduce to
$
\accentset{\circ}{\operatorname{Ric}}({\partial_i,\partial_j})
=
2\,\eta(K_{\partial_i}\partial_j)
$ and $
\accentset{\circ}{\operatorname{Ric}}^{*}({\partial_i,\partial_j})
=
-2\,\eta(K_{\partial_i}\partial_j)
$.
 Finally,
	\[
	|E|^2=\frac{9}{2},
	\qquad
	|K|^2=\frac{7}{2},
	\qquad
	r^{\mathbf y}+|E|^2-|K|^2
	=
	-1+\frac{9}{2}-\frac{7}{2}
	=
	0
	=
	\accentset{\circ}{r}
	=
	\accentset{\circ}{r}^{*}.
	\]
\end{example}
\section{The $\alpha$-SSNS Connection}
A fundamental feature of statistical geometry is the one-parameter
family of \(\alpha\)-connections. Given a pair of dual connections
\(\nabla\) and \(\nabla^*\), the \(\alpha\)-connection is defined by
\[
\nabla^{(\alpha)}
=
\frac{1+\alpha}{2}\nabla
+
\frac{1-\alpha}{2}\nabla^*,
\qquad
\alpha\in\mathbb{R}.
\]
Thus, the cases \(\alpha=1\), \(\alpha=-1\), and \(\alpha=0\)
correspond, respectively, to \(\nabla\), \(\nabla^*\), and the
Levi--Civita connection $\nabla^g$. As shown in \cite{Zhang2007},
\((g,\nabla^{(\alpha)})\) is also a statistical structure on
\(\mathcal M\), and the curvature tensor \(R^{(\alpha)}\) of
\(\nabla^{(\alpha)}\) can be expressed in terms of the curvature
tensors associated with \(\nabla\) and \(\nabla^*\). In particular, for any \(Y,Z\in\mathfrak{X}(\mathcal{M})\), the Ricci
tensor of \(\nabla^{(\alpha)}\) satisfies
\begin{align*}
	{\operatorname{Ric}}^{(\alpha)}(Y,Z)
	={}&
	\frac{1+\alpha}{2} {\operatorname{Ric}}(Y,Z)
	+
	\frac{1-\alpha}{2} {\operatorname{Ric}}^{*}(Y,Z)
	-
	(	{1-\alpha^2})
	(
	\tau(K_YZ)-g( K_Y,K_Z))
	.
\end{align*}
Motivated by this construction, we consider the SSNS connection
$\accentset{\circ}{\nabla}$ and its dual
$\accentset{\circ}{\nabla}^{*}$ on the statistical manifold
$(\mathcal{M},g,\nabla)$ and introduce a one-parameter family
of connections as follows:

\begin{equation}\label{alpha}
	\accentset{\circ}{\nabla}^{(\alpha)}
	=
	\frac{1+\alpha}{2}\accentset{\circ}{\nabla}
	+
	\frac{1-\alpha}{2}\accentset{\circ}{\nabla}^{*},
	\qquad
	\alpha\in\mathbb{R}.
\end{equation}
A direct calculation shows that the torsion tensor of $\accentset{\circ}{\nabla}^{(\alpha)}$ is given by
\[
\accentset{\circ}{T}^{(\alpha)}(X,Y)
=\eta(Y)X-
\eta(X)Y 
,
\qquad
\forall X,Y\in\mathfrak{X}(\mathcal M),
\]
while its covariant derivative of the metric satisfies
\[
\accentset{\circ}{\nabla}^{(\alpha)} g
=
\alpha \,\nabla g.
\]
Thus, whenever $\nabla g\neq0$, the connection $\accentset{\circ}{\nabla}^{(\alpha)}$ is semi-symmetric and non-metric for $\alpha\neq0$. In particular,
\[
\accentset{\circ}{\nabla}^{(1)}
=
\accentset{\circ}{\nabla},
\qquad
\accentset{\circ}{\nabla}^{(-1)}
=
\accentset{\circ}{\nabla}^{*}.
\]
Moreover, using \eqref{LLL1}, the intermediate case $\alpha=0$ reduces to
the classical Yano semi-symmetric metric connection:
\[
\accentset{\circ}{\nabla}^{(0)}
=
\frac12
\left(
\accentset{\circ}{\nabla}
+
\accentset{\circ}{\nabla}^{*}
\right)
=
\nabla^{\mathbf y}.
\]
Then, using \eqref{LLL1} in \eqref{alpha}, it follows that
\begin{align}\label{S21}
	\accentset{\circ}{\nabla}^{(\alpha)}
	=
	\nabla^{\mathbf y}+\alpha K.
\end{align}
The above definition of $\accentset{\circ}{\nabla}^{(\alpha)}$ is equivalent to that given by (\ref{alpha}), with
$
\accentset{\circ}{\nabla}^{*(\alpha)} = \accentset{\circ}{\nabla}^{(-\alpha)}.
$

We denote the curvature tensor of the connection
$\accentset{\circ}{\nabla}^{(\alpha)}$ by
$\accentset{\circ}{R}^{(\alpha)}$.
So, from (\ref{S21})
and the definition of the curvature tensor, we get
	\[
{
	\begin{aligned}
		\accentset{\circ}{R}^{(\alpha)}(X,Y)Z
		={}&
		R^{\mathbf y}(X,Y)Z
		+\alpha\Big((\nabla^{\mathbf y}_XK)(Y,Z)
		-(\nabla^{\mathbf y}_YK)(X,Z)\Big)\\
		&+\alpha K(T^{\mathbf y}(X,Y),Z)
		+\alpha^2[K_X,K_Y]Z,
\end{aligned}}
\]
for any $X,Y,Z\in\mathfrak{X}(\mathcal M)$.
Using Theorem~\ref{th11} and the above equation, we obtain
\begin{align}\label{S501}
			\accentset{\circ}{R}^{(\alpha)}(X,Y)Z
		=
		\frac{\alpha(1+\alpha)}{2}	\accentset{\circ}{R}(X,Y)Z
		+
		\frac{\alpha(\alpha-1)}{2}	\accentset{\circ}{R}^{*}(X,Y)Z
		+
		(1-\alpha^2)R^{\mathbf y}(X,Y)Z.
\end{align}
	Taking the $g$-trace of the curvature identity in
	(\ref{S501}) gives
		\begin{align}\label{Q4}
		\accentset{\circ}{\operatorname{Ric}}^{(\alpha)}(Y,Z)
		={}&
		\frac{\alpha(1+\alpha)}{2}\accentset{\circ}{\operatorname{Ric}}(Y,Z)
		+
		\frac{\alpha(\alpha-1)}{2}\accentset{\circ}{\operatorname{Ric}}^{*}(Y,Z)
		+(1-\alpha^2)\operatorname{Ric}^{\mathbf y}(Y,Z).
	\end{align}
	In particular, from (\ref{S501}) and (\ref{Q4}), we recover the following special cases:
$
	\accentset{\circ}{R}^{(1)}=\accentset{\circ}{R}$, $
	\accentset{\circ}{R}^{(-1)}=\accentset{\circ}{R}^{*}$ and $
	\accentset{\circ}{R}^{(0)}=R^{\mathbf y},
$
	and consequently,
$
	\accentset{\circ}{\operatorname{Ric}}^{(1)}=\accentset{\circ}{\operatorname{Ric}}$, $
	\accentset{\circ}{\operatorname{Ric}}^{(-1)}=\accentset{\circ}{\operatorname{Ric}}^{*}$ and $
	\accentset{\circ}{\operatorname{Ric}}^{(0)}=\operatorname{Ric}^{\mathbf y}.
$

	Using (\ref{Q1}) and (\ref{Q2}) in (\ref{Q4}), we find 
that Ricci tensor $\accentset{\circ}{\operatorname{Ric}}^{(\alpha)}$ is symmetric, i.e.,
\[
\accentset{\circ}{\operatorname{Ric}}^{(\alpha)}(Y,Z)=\accentset{\circ}{\operatorname{Ric}}^{(\alpha)}(Z,Y),
\]
for all $Y,Z\in\mathfrak{X}(\mathcal{M})$, if and only if
\begin{align}\label{Q6}
{
	\frac{\alpha(1+\alpha)}{2}\big(\operatorname{Ric}(Y,Z)-\operatorname{Ric}(Z,Y)\big)
	+
	\frac{\alpha(\alpha-1)}{2}\big(\operatorname{Ric}^{*}(Y,Z)-\operatorname{Ric}^{*}(Z,Y)\big)
	=
	(n-2)\,d\eta(Y,Z).
}
\end{align}
According to the above equation and Proposition~\ref{Leila78}, it follows that 

\begin{corollary}
	Let $(\mathcal{M},g,\nabla)$ be an $n$-dimensional conjugate Ricci-symmetric statistical manifold, i.e., $\operatorname{Ric}=\operatorname{Ric}^{*}$. 
	Then the following conditions are equivalent:
	\begin{enumerate}
		\item The Ricci tensor $\accentset{\circ}{\operatorname{Ric}}^{(\alpha)}$ of the $\alpha$-SSNS connection is symmetric.
		\item $(n-2)\,d\eta=0$.
	\end{enumerate}
	In particular, if $n=2$, the symmetry condition holds automatically; while for $n\neq 2$, it is equivalent to the $1$-form $\eta$ being closed, i.e., $d\eta=0$.
\end{corollary}

We now express the conjugate Ricci-symmetry condition for $\accentset{\circ}{\operatorname{Ric}}^{(\alpha)}$ directly in terms of the Ricci tensors $\operatorname{Ric}$ and $\operatorname{Ric}^{*}$ of the statistical connection and its dual.
\\
From (\ref{Q4}), the $\alpha$-SSNS Ricci tensor satisfies
\[
\accentset{\circ}{\operatorname{Ric}}^{(\alpha)}-\accentset{\circ}{\operatorname{Ric}}^{(-\alpha)}
=
\alpha\big(\accentset{\circ}{\operatorname{Ric}}-\accentset{\circ}{\operatorname{Ric}}^{*}\big).
\]
Hence, for $\alpha\neq 0$, the conjugate Ricci-symmetry condition
\[
\accentset{\circ}{\operatorname{Ric}}^{(\alpha)}(Y,Z)=\accentset{\circ}{\operatorname{Ric}}^{(-\alpha)}(Y,Z),
\]
is equivalent to $\accentset{\circ}{\operatorname{Ric}}=\accentset{\circ}{\operatorname{Ric}}^{*}$. Using Corollary \ref{L6}, this becomes
\begin{align}\label{Q5}
{
	\operatorname{Ric}(Y,Z)-\operatorname{Ric}^{*}(Y,Z)
	=
	2(g(Y,Z)\tau(\xi)-n\,\eta(K_YZ)).
}
\end{align}

We summarize this in the following proposition.

\begin{proposition}
	Let $(\mathcal{M},g,\nabla)$ be an $n$-dimensional statistical manifold, and let $\accentset{\circ}{\nabla}^{(\alpha)}$ be its $\alpha$-SSNS connection.
		 If $\alpha\neq0$, then $\accentset{\circ}{\operatorname{Ric}}^{(\alpha)}$ is conjugate Ricci-symmetric if and only if condition (\ref{Q5}) holds.
\end{proposition}

\begin{corollary}
	Let $(\mathcal{M},g,\nabla)$ be an $n$-dimensional conjugate Ricci-symmetric statistical manifold, i.e., $\operatorname{Ric}=\operatorname{Ric}^{*}$. 
	Then, for $\alpha\neq 0$, the following conditions are equivalent:
	\begin{enumerate}
		\item The Ricci tensor $\accentset{\circ}{\operatorname{Ric}}^{(\alpha)}$ of the $\alpha$-SSNS connection is conjugate Ricci-symmetric.
		\item $n\,\eta(K_YZ)=g(Y,Z)\,\tau(\xi)$ for all $Y,Z\in\mathfrak{X}(\mathcal{M})$.
	\end{enumerate}
\end{corollary}
\section{Warped Product Statistical Manifolds with Semi-Symmetric Non-Metric Statistical Connections}

In this section, we study warped product statistical manifolds equipped
with the semi-symmetric non-metric statistical (SSNS) connection
introduced in the previous section. We investigate the interaction of
the SSNS connection with the warped product structure and derive the
corresponding curvature formulas according to whether the associated
vector field is tangent to the base or to the fiber.

Let $(M,g_M,\nabla^M)$ and $(N,g_N,\nabla^N)$ be statistical manifolds of dimensions $p$ and $q$, respectively, and let
$f$ be a smooth positive function on $M$.
Let $n=p+q$ denote the dimension of $\mathcal M$.
The warped product manifold is
$\mathcal M=M\times_f N$
endowed with the metric
\[
g=\pi^*g_M+(f\circ\pi)^2\sigma^*g_N,
\]
where $\pi:\mathcal M\to M$ and $\sigma:\mathcal M\to N$ are the canonical projections.
The tangent bundle splits as
\[
T_{(p,q)} \mathcal M= T_pM \oplus T_qN.
\]
For simplicity, vector fields on $M$ and $N$ are identified with their horizontal and vertical lifts to $\mathcal M$, respectively.

\begin{proposition} \cite{Todjihounde2006}\label{LL2}
	For $X,Y\in \mathfrak{X}(M)$ and $U,V\in \mathfrak{X}(N)$, the statistical connection $\nabla$ on
	$\mathcal M=M\times_f N$ and its dual connection $\nabla^*$ satisfy
	\[
	\begin{aligned}
		\text{\rm(i)}&\quad
		\nabla_XY \text{ and } \nabla^*_XY
		\text{ are the horizontal lifts of }
		\nabla^M_XY \text{ and } \nabla^{M*}_XY,
		\text{ respectively},\\[1mm]
		\text{\rm(ii)}&\quad
		\nabla_XU=\nabla_UX=\nabla^*_XU=\nabla^*_UX
		=\frac{X(f)}{f}\,U,\\[1mm]
		\text{\rm(iii)}&\quad
		\text{the components normal to the fibers of }
		\nabla_UV \text{ and } \nabla^*_UV
		\text{ are both equal to }
		-\frac{g(U,V)}{f}\operatorname{grad}f,\\[1mm]
		\text{\rm(iv)}&\quad
		\text{the tangential components of }
		\nabla_UV \text{ and } \nabla^*_UV
		\text{ are the vertical lifts of }
		\nabla^N_UV \text{ and } \nabla^{N*}_UV,
		\text{ respectively}.
	\end{aligned}
	\]
\end{proposition}

From Proposition~\ref{LL2}, the difference tensor
$K$ on $\mathcal M$ for
$X,Y\in\mathfrak{X}(M)$ and $U,V\in\mathfrak{X}(N)$ has the following decomposition:
\[
\begin{aligned}
	K(X,Y)&=K^M(X,Y),\\
	K(X,U)&=K(U,X)=0,\\
	K(U,V)&=K^N(U,V).
\end{aligned}
\]
For each smooth function $f$ on $M$, we associate a pair of Hessians
$H^f$ and $H^{*f}$ given by
\begin{equation*}
	\begin{aligned}
		H^f(X,Y)
		&=
		X(Y(f))-(\nabla^M_XY)(f),\\[1mm]
		H^{*f}(X,Y)
		&=
		X(Y(f))-(\nabla^{M*}_XY)(f).
	\end{aligned}
\end{equation*}
Since $\nabla^M-\nabla^{M*}=2K$, the Hessians $H^f$, $H^{*f}$ and the
difference tensor $K$ are related by
\begin{equation*}
	H^f(X,Y)-H^{*f}(X,Y)=-2K^M_{X}Y(f).
\end{equation*}

\begin{proposition}\label{LL3}\cite{Todjihounde2006}
	Let $(\mathcal M=M\times_f N,g,\nabla)$ be a warped product statistical manifold
	as in Proposition~\ref{LL2}. Then, for
	$X,Y,Z\in\mathfrak{X}(M)$ and $U,V,W\in\mathfrak{X}(N)$, the curvature tensor $R$
	of the statistical connection $\nabla$ satisfies
	\[
	\begin{aligned}
		\text{\rm(i)}\quad&
		R(X,Y)Z \text{ is the horizontal lift of } R^M(X,Y)Z,\\[1mm]
		\text{\rm(ii)}\quad&
		R(U,X)Y=-\frac{H^f(X,Y)}{f}\,U,\\[1mm]
		\text{\rm(iii)}\quad&
		R(X,Y)U=R(U,V)X=0,\\[1mm]
		\text{\rm(iv)}\quad&
		R(X,U)V=-\frac{g(U,V)}{f}\,
		\nabla^M_X(\operatorname{grad}f),\\[1mm]
		\text{\rm(v)}\quad&
		R(U,V)W = R^N(U,V)W
		+
		\frac{\|\operatorname{grad}f\|^2}{f^2}
		\bigl(g(U,W)V-g(V,W)U\bigr),
	\end{aligned}
	\]
	where $R^M$ and $R^N$ are the curvature tensors with respect to
	$\nabla^M$ and $\nabla^N$, respectively.
		The corresponding identities for the dual curvature tensor $R^*$ are
	obtained by replacing $\nabla^M$, $\nabla^N$, $R^M$, and $R^N$ with
	$\nabla^{M*}$, $\nabla^{N*}$, $R^{M*}$, and $R^{N*}$, respectively.
\end{proposition}

\begin{lemma}\label{lem2}\cite{Aytimur2018}
		Let $(\mathcal M=M\times_f N,g,\nabla)$ be a warped product statistical manifold
	. 	The Ricci tensors $\operatorname{Ric}$ and $\operatorname{Ric}^*$ of the statistical connections $\nabla$ and $\nabla^*$, respectively satisfy 
			\begin{align*}
		&\quad \operatorname{Ric}(X,Y) = \operatorname{Ric}^{M}(X,Y) - \frac{q}{f} H^f(X,Y),  \\
	&\quad \operatorname{Ric}(U,V) = \operatorname{Ric}^{N}(U,V) - g(U,V)( \frac{\Delta f}{f} + (q-1)\frac{\|\operatorname{grad} f\|^2}{f^2} ), \\
		&\quad \operatorname{Ric}^*(X,Y) = \operatorname{Ric}^{M*}(X,Y) - \frac{q}{f} H^{*f}(X,Y),  \\
		&\quad \operatorname{Ric}^*(U,V) = \operatorname{Ric}^{N*}(U,V) - g(U,V)( \frac{\Delta^* f}{f} + (q-1)\frac{\|\operatorname{grad} f\|^2}{f^2} ), 
	\end{align*}
and $\operatorname{Ric}(X,U) = \operatorname{Ric}^*(X,U) = 0$, 	for any $X,Y\in \mathfrak{X}(M)$ and $U,V\in \mathfrak{X}(N)$.
\end{lemma}
From the above lemma, we have:
\begin{corollary}\label{prop2}
	Let $(\mathcal M=M\times_fN, g, \nabla)$ be a warped product statistical manifold.
	Then $\mathcal M$ is conjugate Ricci-symmetric, i.e.,
	$
	\operatorname{Ric}=\operatorname{Ric}^*,
	$
	if and only if
	\begin{align*}
		&	\operatorname{Ric}^{M}(X,Y)-\operatorname{Ric}^{M*}(X,Y)
	=
		-\frac{2q}{f} \, (K^M_XY)f,
	\\
	&	\operatorname{Ric}^{N}(U,V)-\operatorname{Ric}^{N*}(U,V)
		=
		2f \, g_N(U,V) \, \tau^M(\operatorname{grad}f),
		\end{align*}
	for all $X,Y\in\mathfrak X(M)$ and
	$U,V\in\mathfrak X(N)$.
\end{corollary}


Since the SSNS connection is defined on the warped product statistical
manifold $(\mathcal M=M\times_f N,g,\nabla)$, we distinguish the cases
according to whether the associated vector field $\xi$ is tangent to the
base or to the fiber. If $\xi\in\mathfrak{X}(M)$, then the horizontal distribution
is preserved by $\accentset{\circ}{\nabla}$, and the induced statistical manifold
$(M,g_M,\nabla^M)$ carries the induced SSNS connection
$\accentset{\circ}{\nabla}^{M}$. If $\xi\in\mathfrak{X}(N)$, then the vertical component
of $\accentset{\circ}{\nabla}_UV$ defines an induced SSNS connection
$\accentset{\circ}{\nabla}^{N}$ on the fiber statistical manifold
$(N,g_N,\nabla^N)$. The corresponding curvature tensors are denoted by
$\accentset{\circ}{R}^{M}$ and $\accentset{\circ}{R}^{N}$, respectively.

\begin{remark}\label{remark1}
	Following the standard $\alpha$-connection construction for statistical
	manifolds \cite{Zhang2007}, we introduce the $\alpha$-connections
	on the base statistical manifold $(M,g_M,\nabla^M)$ by
	\begin{align}\label{S20}
	\nabla^{M(\alpha)}
	=
	\frac{1+\alpha}{2}\nabla^M
	+
	\frac{1-\alpha}{2}\nabla^{M*},
	\end{align}
	which yields
	\begin{align}\label{LM14}
		\nabla^{M(\alpha)}
		=
		\nabla^{g_M}+\alpha K^M.
	\end{align}
	Thus, $(g_M,\nabla^{M(\alpha)})$ is a statistical structure on $M$.
	Similarly, we denote the corresponding $\alpha$-connection on
	$(N,g_N,\nabla^N)$ by $\nabla^{N(\alpha)}$.
\end{remark}

Let $X,Y\in\mathfrak{X}(M)$ and $U\in\mathfrak{X}(N)$.
Since $X$, $Y$ and $[X,Y]$ are horizontal lifts from $M$, whereas $U$ is a
vertical vector field, the standard properties of warped product manifolds
(see \cite{ONeill1983}) imply that
\begin{equation*}
	g(X,U)=g(Y,U)=0,
	\qquad
	[X,U]=[Y,U]=0.
\end{equation*}

Now assume that $\xi\in\mathfrak{X}(M)$. For $X,Y\in\mathfrak{X}(M)$, by
\eqref{alpha}, it follows
\begin{align*}
	\accentset{\circ}{\nabla}^{(\alpha)}_X Y
	={}&
	\frac{1+\alpha}{2}\accentset{\circ}{\nabla}_X Y
	+
	\frac{1-\alpha}{2}\accentset{\circ}{\nabla}^{*}_X Y.
\end{align*}
Using Definition~\ref{L2} in the above equation, we have
\begin{align*}
	\accentset{\circ}{\nabla}^{(\alpha)}_X Y
	={}&
	\frac{1+\alpha}{2}
	\left(
	\nabla_XY+\eta(Y)X-g(X,Y)\xi
	\right)
	+
	\frac{1-\alpha}{2}
	\left(
	\nabla^*_XY+\eta(Y)X-g(X,Y)\xi
	\right).
\end{align*}
Hence, from Proposition~\ref{LL2}, we obtain
\begin{align*}
	\accentset{\circ}{\nabla}^{(\alpha)}_X Y
	={}&
	\frac{1+\alpha}{2}\nabla^M_XY
	+
	\frac{1-\alpha}{2}\nabla^{M*}_XY
	+
	\eta(Y)X-g(X,Y)\xi.
\end{align*}
This and (\ref{S20}) imply
\begin{align}\label{S31}
	\accentset{\circ}{\nabla}^{(\alpha)}_X Y
	=
	\nabla^{M(\alpha)}_X Y
	+\eta(Y)X-g(X,Y)\xi
	=
	\accentset{\circ}{\nabla}^{M(\alpha)}_X Y.
\end{align}
If $X\in\mathfrak{X}(M)$ and $U\in\mathfrak{X}(N)$, we have
\[
\accentset{\circ}{\nabla}^{(\alpha)}_X U
=
\frac{1+\alpha}{2}\accentset{\circ}{\nabla}_XU
+
\frac{1-\alpha}{2}\accentset{\circ}{\nabla}^{*}_XU.
\]
Applying Proposition~\ref{LL2} and Definition~\ref{L2}, we obtain
\[
\accentset{\circ}{\nabla}_XU
=
\accentset{\circ}{\nabla}^{*}_XU
=
\frac{X(f)}{f}U.
\]
Thus, (\ref{alpha}) leads to
\[
\accentset{\circ}{\nabla}^{(\alpha)}_X U
=
\frac{X(f)}{f}U.
\]
Similarly, it follows that
\begin{align*}
	\accentset{\circ}{\nabla}^{(\alpha)}_U X
	={}&
	\frac{1+\alpha}{2}
	\left(
	\nabla_UX+\eta(X)U
	\right)
	+
	\frac{1-\alpha}{2}
	\left(
	\nabla^*_UX+\eta(X)U
	\right)
	=
	(
	\frac{X(f)}{f}+\eta(X)
	)U.
\end{align*}
Let $U,V\in\mathfrak{X}(N)$. We get
\begin{align*}
	\accentset{\circ}{\nabla}^{(\alpha)}_U V
	={}&
	\frac{1+\alpha}{2}
	\left(
	\nabla_UV-g(U,V)\xi
	\right)
	+
	\frac{1-\alpha}{2}
	\left(
	\nabla^*_UV-g(U,V)\xi
	\right).
\end{align*}
According to Proposition~\ref{LL2}, this becomes
\begin{align*}
	\accentset{\circ}{\nabla}^{(\alpha)}_U V
	=
	\frac{1+\alpha}{2}
	(
	-\frac{g(U,V)}{f}\operatorname{grad}f
	+\nabla^N_UV
	)
+
	\frac{1-\alpha}{2}
	(
	-\frac{g(U,V)}{f}\operatorname{grad}f
	+\nabla^{N*}_UV
	)
	-g(U,V)\xi.
\end{align*}
Therefore, from the last equation implies
\begin{align*}
	\accentset{\circ}{\nabla}^{(\alpha)}_U V
	=
	-\frac{g(U,V)}{f}\operatorname{grad}f
	+
	\nabla^{N(\alpha)}_U V
	-g(U,V)\xi.
\end{align*}

Hence, we have the following proposition.
\begin{proposition}\label{prop4}
	Let $(\mathcal M=M\times_fN,g,\nabla)$ be a warped product statistical manifold
	endowed with the $\alpha$-SSNS connection
	$\accentset{\circ}{\nabla}^{(\alpha)}$, with $\xi\in\mathfrak{X}(M)$.
	For $X,Y\in\mathfrak{X}(M)$ and $U,V\in\mathfrak{X}(N)$, we have
	\[
	\begin{aligned}
		\begin{cases}
			\accentset{\circ}{\nabla}^{(\alpha)}_X Y
			=
			\accentset{\circ}{\nabla}^{M(\alpha)}_X Y,
			\\[1mm]
			\accentset{\circ}{\nabla}^{(\alpha)}_X U
			=
			\dfrac{X(f)}{f}U,
			\\[1mm]
			\accentset{\circ}{\nabla}^{(\alpha)}_U X
			=
			(\eta(X)+\dfrac{X(f)}{f})U,
			\\[1mm]
			\accentset{\circ}{\nabla}^{(\alpha)}_U V
			=
			-\dfrac{g(U,V)}{f}\operatorname{grad}f
			+
			\nabla^{N(\alpha)}_U V
			-g(U,V)\xi.
		\end{cases}
	\end{aligned}
	\]
In particular, the choices $\alpha=1$, $\alpha=-1$, and $\alpha=0$
correspond to the SSNS connection
$\accentset{\circ}{\nabla}$, its dual connection
$\accentset{\circ}{\nabla}^{*}$, and the Yano connection
$\nabla^{\mathbf y}$, respectively.
\end{proposition}
Similarly, by the definition of the $\alpha$-SSNS connection in~\eqref{alpha}
and Proposition~\ref{LL2}, we obtain the following result for
$\xi\in\mathfrak{X}(N)$.
\begin{proposition}
Let $(\mathcal M=M\times_fN,g,\nabla)$ be a warped product statistical manifold
equipped with the $\alpha$-SSNS connection
$\accentset{\circ}{\nabla}^{(\alpha)}$, where $\xi\in\mathfrak{X}(N)$.
For $X,Y\in\mathfrak{X}(M)$ and $U,V\in\mathfrak{X}(N)$, the following identities hold:
	\begin{align*}
		\begin{cases}
			\accentset{\circ}{\nabla}^{(\alpha)}_X Y
			&=
			\nabla^{M(\alpha)}_XY-g(X,Y)\xi,
			\\[1mm]
			\accentset{\circ}{\nabla}^{(\alpha)}_X U
			&=
			\eta(U)X+\dfrac{X(f)}{f}U,
			\\[1mm]
			\accentset{\circ}{\nabla}^{(\alpha)}_U X
			&=
			\dfrac{X(f)}{f}U,
			\\[1mm]
			\accentset{\circ}{\nabla}^{(\alpha)}_U V
			&=
			-\dfrac{g(U,V)}{f}\operatorname{grad}f
			+\accentset{\circ}{\nabla}^{N(\alpha)}_UV.
		\end{cases}
		\end{align*}
				\end{proposition}
The $\alpha$-Hessian of a smooth function $f$ on the base
statistical manifold $(M,g_M,\nabla^{M(\alpha)})$ is defined by
\begin{align}
	H^{(\alpha)f}(X,Y)
	=
	X(Y(f))-(\nabla^{M(\alpha)}_X Y)(f), \ \ \ \ \forall X,Y\in\mathfrak{X}(M).
\end{align}
\begin{theorem}\label{thm6}
	Let $(\mathcal M=M\times_fN,g,\nabla)$ be a warped product statistical manifold endowed with the $\alpha$-SSNS connection $\accentset{\circ}{\nabla}^{(\alpha)}$ with $\xi\in\mathfrak{X}(M)$. For all $X,Y,Z\in\mathfrak{X}(M)$ and $U,V,W\in\mathfrak{X}(N)$, the curvature tensor of $\accentset{\circ}{\nabla}^{(\alpha)}$ satisfies
	\begin{align}
		\accentset{\circ}{R}^{(\alpha)}(X,Y)Z &= \accentset{\circ}{R}^{M(\alpha)}(X,Y)Z, \label{C1}\\
		\accentset{\circ}{R}^{(\alpha)}(X,Y)U &= \accentset{\circ}{R}^{(\alpha)}(U,V)X = 0, \label{C2}\\
		\accentset{\circ}{R}^{(\alpha)}(U,X)Y &= [-\frac{H^{(\alpha)f}(X,Y)}{f}-(\nabla^{g_M}_X\eta)(Y)+\alpha\,\eta(K_XY)+\eta(X)\eta(Y)\label{C3} \\
		&\qquad\qquad -g(X,Y)(\eta(\xi)+\frac{\xi(f)}{f})]U, \nonumber\\
		\accentset{\circ}{R}^{(\alpha)}(X,U)V &= -g(U,V)[\frac{1}{f}\nabla^{g_M}_X(\operatorname{grad}f)+\frac{\alpha}{f}K_X(\operatorname{grad}f)+\nabla^{g_M}_X\xi+\alpha K_X\xi \label{C4}\\
		&\qquad\qquad +(\frac{\xi(f)}{f}+\eta(\xi))X-\eta(X)\xi], \nonumber\\
		\accentset{\circ}{R}^{(\alpha)}(U,V)W &= R^{N(\alpha)}(U,V)W+\Lambda_{\mathrm{eff}}\bigl(g(U,W)V-g(V,W)U\bigr), \label{C5}
	\end{align}
	where $R^{N(\alpha)}$ is the curvature tensor of  $\nabla^{N(\alpha)}$ and
\[
\Lambda_{\mathrm{eff}}=\frac{\|\operatorname{grad}f\|^2}{f^2}+\frac{2}{f}\xi(f)+\eta(\xi).
\]
\end{theorem}
\begin{proof}
According to Proposition~\ref{prop4}, for
$X,Y\in\mathfrak{X}(M)$, we have
$
\accentset{\circ}{\nabla}^{(\alpha)}_X Y
=
\accentset{\circ}{\nabla}^{M(\alpha)}_X Y.
$
Hence, by the definition of the curvature tensor, we obtain
\eqref{C1}.
	For $X,Y\in\mathfrak{X}(M)$ and $U\in\mathfrak{X}(N)$, Proposition~\ref{prop4}
	gives
	\[
	\begin{aligned}
		\accentset{\circ}{R}^{(\alpha)}(X,Y)U
		={}&
		X\!(\frac{Y(f)}{f})U
		-Y\!(\frac{X(f)}{f})U
		-\frac{[X,Y](f)}{f}U=0,
	\end{aligned}
	\]
	which proves the first identity in \eqref{C2}.
 	Similarly, for $U,V\in\mathfrak{X}(N)$ and $X\in\mathfrak{X}(M)$, Proposition~\ref{prop4}
 	yields
 $
 	\accentset{\circ}{R}^{(\alpha)}(U,V)X=0,
 $
 	and hence \eqref{C2} follows.
For $X,Y\in\mathfrak{X}(M)$ and $U\in\mathfrak{X}(N)$, since $[U,X]=0$, we have
	\begin{align}\label{LM11}
	\accentset{\circ}{R}^{(\alpha)}(U,X)Y
	=
	\accentset{\circ}{\nabla}^{(\alpha)}_U\accentset{\circ}{\nabla}^{(\alpha)}_X Y
	-
	\accentset{\circ}{\nabla}^{(\alpha)}_X\accentset{\circ}{\nabla}^{(\alpha)}_U Y
	.
	\end{align}
From Proposition~\ref{prop4}, it follows
	\[
	\accentset{\circ}{\nabla}^{(\alpha)}_U\accentset{\circ}{\nabla}^{(\alpha)}_X Y
	=\eta(	\accentset{\circ}{\nabla}^{M(\alpha)}_X Y)U+\frac{1}{f}(	\accentset{\circ}{\nabla}^{M(\alpha)}_X Y)(f)U
,
	\]
	and
	\[
	\accentset{\circ}{\nabla}^{(\alpha)}_X\accentset{\circ}{\nabla}^{(\alpha)}_U Y
	=(X(\eta(Y))
	+\frac{X(Y(f))}{f}+\eta(Y)\frac{X(f)}{f})U.
	\]
	Using (\ref{S31}) and two above equations in (\ref{LM11}), we get (\ref{C3}).
For $X\in\mathfrak{X}(M)$ and $U,V\in\mathfrak{X}(N)$, 
\begin{align}\label{S50}
	\accentset{\circ}{R}^{(\alpha)}(X,U)V
	=
	\accentset{\circ}{\nabla}^{(\alpha)}_X
	\accentset{\circ}{\nabla}^{(\alpha)}_U V
	-
	\accentset{\circ}{\nabla}^{(\alpha)}_U
	\accentset{\circ}{\nabla}^{(\alpha)}_X V.
\end{align}
Since
\[
X(g(U,V))=\frac{2X(f)}{f}g(U,V),
\]
Proposition~\ref{prop4} gives
\[
\begin{aligned}
	\accentset{\circ}{\nabla}^{(\alpha)}_X
	\accentset{\circ}{\nabla}^{(\alpha)}_U V
	={}&
	\frac{X(f)}{f}\nabla^{N(\alpha)}_U V
	-g(U,V)[
	\frac{1}{f}\accentset{\circ}{\nabla}^{(\alpha)}_X(\operatorname{grad}f)
	+\accentset{\circ}{\nabla}^{(\alpha)}_X\xi
	+\frac{X(f)}{f}(\frac{\operatorname{grad}f}{f}
	+2\xi)
	],
\end{aligned}
\]
and
\[
\accentset{\circ}{\nabla}^{(\alpha)}_U
\accentset{\circ}{\nabla}^{(\alpha)}_X V
=
\frac{X(f)}{f}
(
-\frac{g(U,V)}{f}\operatorname{grad}f
+\nabla^{N(\alpha)}_U V
-g(U,V)\xi
).
\]
Substituting \eqref{LM14} and \eqref{S31} into the above expressions
and then using \eqref{S50}, we obtain \eqref{C4}.
	For $U,V,W\in\mathfrak{X}(N)$, by the definition of the curvature tensor, we have
\begin{align}\label{S45}
	\accentset{\circ}{R}^{(\alpha)}(U,V)W
	=
	\accentset{\circ}{\nabla}^{(\alpha)}_U
	\accentset{\circ}{\nabla}^{(\alpha)}_V W
	-
	\accentset{\circ}{\nabla}^{(\alpha)}_V
	\accentset{\circ}{\nabla}^{(\alpha)}_U W
	-
	\accentset{\circ}{\nabla}^{(\alpha)}_{[U,V]}W.
\end{align}
Using Proposition~\ref{prop4}, a direct computation gives
\begin{align*}
	\accentset{\circ}{\nabla}^{(\alpha)}_U
	\accentset{\circ}{\nabla}^{(\alpha)}_V W
	={}&
	\nabla^{N(\alpha)}_U\nabla^{N(\alpha)}_V W
	-\frac{g(U,\nabla^{N(\alpha)}_V W)}{f}
	\operatorname{grad}f
	-g(U,\nabla^{N(\alpha)}_V W)\xi-Ug(V,W)(\frac{\operatorname{grad}f}{f}
	+\xi)\\
	&-\frac{g(V,W)}{f}
	\left(
	\frac{\|\operatorname{grad}f\|^2}{f}
	+\eta(\operatorname{grad}f)
	\right)U
	-g(V,W)
	\left(
	\frac{\xi(f)}{f}+\eta(\xi)
	\right)U .
\end{align*}
Interchanging $U$ and $V$ in the above computation yields the analogous
expression for $\accentset{\circ}{\nabla}^{(\alpha)}_V
\accentset{\circ}{\nabla}^{(\alpha)}_U W$.
Moreover, since $[U,V]$ is vertical, Proposition~\ref{prop4} gives
\[
\accentset{\circ}{\nabla}^{(\alpha)}_{[U,V]}W
=
-\frac{g([U,V],W)}{f}\operatorname{grad}f
+\nabla^{N(\alpha)}_{[U,V]}W
-g([U,V],W)\xi .
\]
Putting two above equations into \eqref{S45} and simplifying, we obtain \eqref{C5}.
\end{proof}

\begin{theorem}\label{thm7}
	Let $(\mathcal{M}=M\times_fN,g,\nabla)$ be a warped product statistical
	manifold endowed with the $\alpha$-SSNS connection
	$\accentset{\circ}{\nabla}^{(\alpha)}$, where $\xi\in\mathfrak{X}(N)$.
	For all $X,Y,Z\in\mathfrak{X}(M)$ and $U,V,W\in\mathfrak{X}(N)$, the
	curvature tensor of $\accentset{\circ}{\nabla}^{(\alpha)}$ satisfies the
	following identities:
	\begin{align*}
			&	\accentset{\circ}{R}^{(\alpha)}(X,Y)Z
		=
		R^{M(\alpha)}(X,Y)Z
		+
		g(\xi,\xi)\bigl[g(X,Z)Y-g(Y,Z)X\bigr]\\
		&
	\ \ \ \ \ \ \ \ \ \ \ \ \ \ \ \ \ 	+
		\frac{1}{f}\bigl[Y(f)g(X,Z)-X(f)g(Y,Z)\bigr]\xi,\nonumber
				\\[2mm]
	&	\accentset{\circ}{R}^{(\alpha)}(X,Y)U
		=
		\frac{\eta(U)}{f}\bigl[X(f)Y-Y(f)X\bigr],
			\\[2mm]
	&	\accentset{\circ}{R}^{(\alpha)}(U,X)Y
		=
		-\frac{H^{(\alpha)f}(X,Y)}{f}\,U
		-
		g(X,Y)\,\accentset{\circ}{\nabla}^{N(\alpha)}_U\xi
		+
		\frac{\eta(U)}{f}
		\Bigl[
		g(X,Y)\operatorname{grad}f
		-
		Y(f)X
		\Bigr],	\\[2mm]
			&	\accentset{\circ}{R}^{(\alpha)}(U,V)X
		=
		\frac{X(f)}{f}\bigl[\eta(V)U-\eta(U)V\bigr],
		\\[2mm]
&	\accentset{\circ}{R}^{(\alpha)}(X,U)V
	={}
	-\frac{g(U,V)}{f}\nabla^{M(\alpha)}_X(\operatorname{grad}f)
	+\frac{g(U,V)X(f)}{f}\xi
	-\frac{\eta(V)X(f)}{f}U
	\\
	&	\ \ \ \ \ \ \ \ \ \ \ \ \ \ \ \ \ +
	\Bigl[
	\eta\bigl(\nabla^{N(\alpha)}_U V\bigr)
	+\eta(V)\eta(U)
	-g(U,V)\eta(\xi)
	-U(\eta(V))
	\Bigr]X,\nonumber
		\\[2mm]
		&	\accentset{\circ}{R}^{(\alpha)}(U,V)W
	=
		\accentset{\circ}{R}^{N(\alpha)}(U,V)W
		+
		\frac{\|\operatorname{grad}f\|^2}{f^2}
		\bigl[g(U,W)V-g(V,W)U\bigr]
		\nonumber
		\\
		&	\ \ \ \ \ \ \ \ \ \ \ \ \ \ \ \ \ +
		\frac{1}{f}\Bigl[
\eta(U)g(V,W)	-\eta(V)g(U,W)
		\Bigr]\operatorname{grad}f,
		\nonumber
			\end{align*}
	where $R^{M(\alpha)}$ and $R^{N(\alpha)}$ denote the curvature tensors of
	the induced $\alpha$-connections on $M$ and $N$, respectively.
\end{theorem}
In the sequel, we derive the Ricci tensor and scalar curvature of the
$\alpha$-SSNS connection on warped product statistical manifolds.

The $\alpha$-Laplacian of a smooth function $f$ on the base statistical
manifold $(M,g_M,\nabla^{M(\alpha)})$ is defined by
\begin{equation}\label{eq1}
	\begin{aligned}
		\Delta^{(\alpha)}f
		=
		\operatorname{div}^{M(\alpha)}(\operatorname{grad}f)
		=
		\sum_{i=1}^{p}\varepsilon_i
		g_M(
		\nabla^{M(\alpha)}_{e_i}\operatorname{grad}f,e_i
		),
	\end{aligned}
\end{equation}
where $\{e_1,\ldots,e_p\}$ is a local $g_M$-orthogonal frame and
$\varepsilon_i=g_M(e_i,e_i)\in\{-1,1\}$. In particular,
\[
\Delta^{(1)}f=\Delta f,
\qquad
\Delta^{(-1)}f=\Delta^*f,
\qquad
\Delta^{(0)}f=\Delta^{g_M}f,
\]
with $\Delta$ and $\Delta^*$ denoting the Laplacians corresponding to
$\nabla^M$ and $\nabla^{M*}$, respectively, and $\Delta^{g_M}$ denoting
the Laplace--Beltrami operator associated with the metric $g_M$.

Using \eqref{LM14} and (\ref{eq1}), we obtain
\begin{align*}
	\Delta^{(\alpha)}f
		&=
	\sum_{i=1}^{p}\varepsilon_i
	g_M\left(
	\nabla^{g_M}_{e_i}\operatorname{grad}f,e_i
	\right)
	+
	\alpha\sum_{i=1}^{p}\varepsilon_i
	g_M\left(
	K^M_{e_i}(\operatorname{grad}f),e_i
	\right)
	=
	\Delta^{g_M}f
	+
	\alpha\,\tau^M(\operatorname{grad}f),	
\end{align*}
where $\tau^M=\operatorname{tr}_{g_M}K^M$.
Similarly, for $\xi\in\mathfrak{X}(M)$, it follows
\begin{align*}
	\operatorname{div}^{M(\alpha)}\xi
=
	\operatorname{div}^{g_M}\xi
	+
	\alpha\,\tau^M(\xi).	
\end{align*}

Let $\xi$ be tangent to the base manifold $M$. Applying the above expressions, the $\alpha$-Ricci tensor of the
$\alpha$-SSNS connection is obtained by tracing the curvature identities
in Theorem~\ref{thm6} as follows.

\begin{theorem}\label{thm8}
Let $(\mathcal{M}=M\times_f N,g,\nabla)$ be a warped product statistical
manifold endowed with the $\alpha$-SSNS connection
$\accentset{\circ}{\nabla}^{(\alpha)}$, and suppose that the associated
vector field $\xi$ is tangent to the base manifold $M$. Then the following identities hold
for the $\alpha$-Ricci tensor $\accentset{\circ}{\operatorname{Ric}}^{(\alpha)}:$
		\begin{enumerate}
		\item[(i)] for $Y,Z\in\mathfrak{X}(M)$,
				\[
			\begin{aligned}
				\accentset{\circ}{\operatorname{Ric}}^{(\alpha)}(Y,Z)
				={}& \accentset{\circ}{\operatorname{Ric}}^{M(\alpha)}(Y,Z)-\frac{q}{f}H^{(\alpha)f}(Y,Z) \\
				&+q\Bigl(-(\nabla^{g_M}_Y\eta)(Z)+\alpha\,\eta(K_YZ)+\eta(Y)\eta(Z)-\bigl(\eta(\xi)+\frac{\xi(f)}{f}\bigr)g(Y,Z)\Bigr).
			\end{aligned}
			\]
				\item[(ii)]  for $U,V\in\mathfrak{X}(N)$,
			\[
		\begin{aligned}
			\accentset{\circ}{\operatorname{Ric}}^{(\alpha)}(U,V)
			=& \operatorname{Ric}^{N(\alpha)}(U,V)-g(U,V)\Bigg[
			\frac{\Delta^{g_M}f
			}{f}+\frac{	\alpha}{f}\,\tau^M(\operatorname{grad}f)+\operatorname{div}^{g_M}\xi
			+
			\alpha\,\tau^M(\xi)\\
			& +(n+q-2)\frac{\xi(f)}{f}+(n-2)\eta(\xi)+(q-1)\frac{\|\operatorname{grad}f\|^2}{f^2}\Bigg].
		\end{aligned}
		\]
			\item[(iii)]  for $X\in\mathfrak{X}(M)$, $U\in\mathfrak{X}(N)$,
		\[
		\accentset{\circ}{\operatorname{Ric}}^{(\alpha)}(X,U)=\accentset{\circ}{\operatorname{Ric}}^{(\alpha)}(U,X)=0.
		\]
			\end{enumerate}
				\end{theorem}
			Let $\xi$ be tangent to the fiber manifold $N$.	By taking the trace of the curvature identities in
				Theorem~\ref{thm7} with respect to a
				pseudo-orthonormal frame adapted to the warped product
				\(\mathcal{M}=M\times_fN\), we obtain the following components of the
				\(\alpha\)-Ricci tensor.
\begin{theorem}
	Let $(\mathcal{M}=M\times_f N,g,\nabla)$ be a warped product statistical
	manifold endowed with the $\alpha$-SSNS connection
	$\accentset{\circ}{\nabla}^{(\alpha)}$. If the associated
	vector field $\xi$ is tangent to the fiber manifold $N$, the $\alpha$-Ricci tensor
	$\accentset{\circ}{\operatorname{Ric}}^{(\alpha)}$ takes the following
	form:
					\begin{enumerate}
		\item[(i)] For $Y,Z\in\mathfrak{X}(M)$,
		\[
	{
			\begin{aligned}
				\accentset{\circ}{\operatorname{Ric}}^{(\alpha)}(Y,Z)
				={}&
				\operatorname{Ric}^{M(\alpha)}(Y,Z)
				-\frac{q}{f}H^{(\alpha)f}(Y,Z)\\
				&-g(Y,Z)\Bigl[
				\operatorname{div}^{N(\alpha)}\xi
				+(n-2)g(\xi,\xi)
				\Bigr].
		\end{aligned}}
		\]
		
		\item[(ii)] For $U,V\in\mathfrak{X}(N)$,
		\[
	{
			\begin{aligned}
				\accentset{\circ}{\operatorname{Ric}}^{(\alpha)}(U,V)
				={}&
				\accentset{\circ}{\operatorname{Ric}}^{N(\alpha)}(U,V)
				-\frac{g(U,V)}{f}\Delta^{M(\alpha)}f\\
				&-(q-1)\frac{\|\operatorname{grad}f\|^2}{f^2}g(U,V)
			-p
				(\accentset{\circ}{\nabla}^{N(\alpha)}_U\eta)(V)
			.
		\end{aligned}}
		\]
		
		\item[(iii)] For $X\in\mathfrak{X}(M)$ and $U\in\mathfrak{X}(N)$,
		\[
	{
			\accentset{\circ}{\operatorname{Ric}}^{(\alpha)}(X,U)
			=
			\frac{q-p}{f}\eta(U)X(f),
		}
		\ \ \ \ \ \ \ 
	{
			\accentset{\circ}{\operatorname{Ric}}^{(\alpha)}(U,X)
			=
			\frac{n-2}{f}\eta(U)X(f).
		}
		\]
	\end{enumerate}
	\end{theorem}

\section{Generalized Robertson--Walker Statistical Spacetimes}

An $n$-dimensional generalized Robertson--Walker (GRW) spacetime is a warped product
$
\mathcal M=I\times_f N,
$
where $I\subset\mathbb R$ is an open interval and $(N,g_N)$ is an $(n-1)$-dimensional Riemannian manifold with the metric
\[
g=-dt^2+f^2(t)g_N.
\]
Let $\partial_t$ be the unit timelike vector field tangent to $I$, that is $g(\partial_t,\partial_t)=-1$. The Levi-Civita connection $\nabla^g$ satisfies
\[
\nabla^g_{\partial_t}\partial_t=0,\qquad
\nabla^g_{\partial_t}U=\nabla^g_U\partial_t=(\ln f)'U,\qquad
\nabla^g_UV=\nabla^{g_N}_UV+(\ln f)'g(U,V)\partial_t.
\]
Set $\xi=\partial_t$. Then
$$
g(\xi,\xi)=-1,\qquad
\eta(X)=g(\xi,X)=-dt(X),\qquad d\eta=0.
$$
Let $(N,g_N,\nabla^N)$ be a statistical manifold with $K^N=\nabla^N-\nabla^{g_N}$. Define a tensor $K$ on $\mathcal M$ by
\[
K(\partial_t,\partial_t)=\nu\,\partial_t,\qquad K(\partial_t,U)=0,\qquad K(U,V)=K^N(U,V),
\]
where $\nu=\nu(t)$ is a smooth function on $I$ and $U,V\in\mathfrak X(N)$. Then
$
\nabla=\nabla^g+K
$
is given by
\begin{align*}
	\nabla_{\partial_t}\partial_t=\nu\partial_t,\qquad
	\nabla_{\partial_t}U=\nabla_U\partial_t=(\ln f)'U,\qquad
	\nabla_UV=\nabla^N_UV+(\ln f)'g(U,V)\partial_t.
\end{align*}
Hence $\nabla$ is a statistical connection on $\mathcal M$, and
$
(\mathcal M=I\times_fN,g,\nabla)
$
is a GRW statistical spacetime.

	For $\alpha\in\mathbb{R}$, let
$\accentset{\circ}{\nabla}^{(\alpha)}$ be the $\alpha$-SSNS connection
associated with the GRW statistical spacetime $\mathcal M$ given by (\ref{alpha}). Then, from
Theorem~\ref{thm8}, we obtain:
\begin{proposition}\label{P1}
		Let
$
(\mathcal M=I\times_f N, g, \nabla)
$
be a GRW statistical spacetime endowed with the
$\alpha$-SSNS connection
$\accentset{\circ}{\nabla}^{(\alpha)}$. Then the $\alpha$-Ricci tensor
$\accentset{\circ}{\operatorname{Ric}}^{(\alpha)}$ has the following
components:
	\[
{
	\begin{aligned}
		\accentset{\circ}{\operatorname{Ric}}^{(\alpha)}
		(\partial_t,\partial_t)
		={}&
		-(n-1)
		(
		\frac{f''}{f}
		-(1+\alpha\nu)\frac{f'}{f}+\alpha\nu
		),
\\
		\accentset{\circ}{\operatorname{Ric}}^{(\alpha)}(U,V)
		={}&
		\operatorname{Ric}^{N(\alpha)}(U,V)
		+g(U,V)[
		\frac{f''}{f}
		-(2n-3-\alpha\nu)\frac{f'}{f}\\
		&+(n-2)(\frac{f'}{f})^2
							+(n-2	-\alpha\nu)
		],\\
\accentset{\circ}{\operatorname{Ric}}^{(\alpha)}
(\partial_t,U)
={}&
\accentset{\circ}{\operatorname{Ric}}^{(\alpha)}
(U,\partial_t)
=0.
\end{aligned}}
\]
	\end{proposition}

Now, we apply Corollary~\ref{prop2} to the special case
$\mathcal M = I \times_f N$, where $M=I$ is one-dimensional.
Let $q=n-1$ and denote by $\partial_t$ the unit timelike vector field on $I$,
so that $g(\partial_t,\partial_t)=-1$.
First, note that since $I$ is one-dimensional, its Ricci tensors vanish identically, i.e.,
$
\operatorname{Ric}^{I}=\operatorname{Ric}^{I*}=0.
$
The horizontal condition in Corollary~\ref{prop2}
for $X=Y=\partial_t$ gives
\begin{align*}
	0
	=
	\operatorname{Ric}^{I}(\partial_t,\partial_t)
	-
	\operatorname{Ric}^{I*}(\partial_t,\partial_t) 
	=
	-\frac{2(n-1)}{f} \,(K_{\partial_t}\partial_t) f=	-\frac{2(n-1)}{f}\nu f',
\end{align*}
which implies
$
\nu f'=0$.
Using the vertical condition in Corollary~\ref{prop2}, it follows
\begin{align}\label{Q9}
\operatorname{Ric}^{N}(U,V)-\operatorname{Ric}^{N*}(U,V)
=
2f \, g_N(U,V) \, \tau^I(\operatorname{grad} f).
\end{align}
Since $\operatorname{grad}f=-f'\partial_t$, a direct computation gives $\tau^I(\operatorname{grad}f)=-f'\nu$. Thus $\nu f'=0$ implies $\tau^I(\operatorname{grad}f)=0$, and \eqref{Q9} reduces to $\operatorname{Ric}^{N}=\operatorname{Ric}^{N*}$. Conversely, if these two conditions hold, then all components of $\operatorname{Ric}-\operatorname{Ric}^*$ vanish. Therefore:
\begin{proposition}
		Let $(\mathcal M=I\times_fN, g, \nabla)$ be a GRW statistical spacetime.
	Then $\mathcal M$ is conjugate Ricci-symmetric, i.e.,
	$
	\operatorname{Ric}=\operatorname{Ric}^*,
	$
	if and only if
	\begin{enumerate}
		\item
		$
		\nu(t)f'(t)=0$,
		\text{for all }$t\in I$;
			\item the fiber $(N,g_N,\nabla^N)$ is conjugate Ricci-symmetric, i.e.,
		$
		\operatorname{Ric}^{N}=\operatorname{Ric}^{N*}.
		$
	\end{enumerate}
	In particular, if $f'\neq0$ on $I$, then $\nu=0$ on $I$, and hence the statistical connection on the base $I$ coincides with its Levi--Civita connection.
\end{proposition}
\begin{definition}
	For a fixed $\alpha\in\mathbb{R}$, a statistical manifold
	$(\mathcal M,g,\nabla)$ is said to be $\alpha$-Einstein with respect to
	the $\alpha$-SSNS connection if there exists a constant
	$\lambda^{(\alpha)}\in\mathbb{R}$ such that
	\begin{align}\label{Q11}
		\accentset{\circ}{\operatorname{Ric}}^{(\alpha)}(X,Y)
		=		\lambda^{(\alpha)}g(X,Y),
	\end{align}
	for all $X,Y\in\mathfrak X(\mathcal M)$.
\end{definition}

	Since the metric $g$ is symmetric, the condition
	\eqref{Q11} implies
	\(
	\accentset{\circ}{\operatorname{Ric}}^{(\alpha)}(X,Y)
	=
	\accentset{\circ}{\operatorname{Ric}}^{(\alpha)}(Y,X).
	\)
	Therefore, the symmetry condition \eqref{Q6} is satisfied.
Hence, in the GRW statistical spacetime , the symmetry condition for $\accentset{\circ}{\operatorname{Ric}}^{(\alpha)}$ reduces to
\begin{align*}
	{
		\frac{\alpha(1+\alpha)}{2}\big(\operatorname{Ric}(U,V)-\operatorname{Ric}(V,U)\big)
	=
		\frac{\alpha(1-\alpha)}{2}\big(\operatorname{Ric}^{*}(U,V)-\operatorname{Ric}^{*}(V,U)\big).
			}
\end{align*}
According to Lemma \ref{lem2}, the above equation is equivalent to 
\begin{align*}
	{
		\frac{\alpha(1+\alpha)}{2}\big(\operatorname{Ric}^N(U,V)-\operatorname{Ric}^N(V,U)\big)
		=
		\frac{\alpha(1-\alpha)}{2}\big(\operatorname{Ric}^{N*}(U,V)-\operatorname{Ric}^{N*}(V,U)\big).
	}
\end{align*}
\begin{corollary}
	On a GRW statistical spacetime $(\mathcal M=I\times_fN, g, \nabla)$, if
	 the fiber statistical manifold $(N,g_N,\nabla^N)$ is conjugate Ricci-symmetric, i.e.,
		$
		\operatorname{Ric}^{N}=\operatorname{Ric}^{N*},
		$
	then the Ricci tensor $\accentset{\circ}{\operatorname{Ric}}^{(\alpha)}$ is symmetric.
	\end{corollary}

Suppose that the GRW statistical spacetime
$(\mathcal M=I\times_f N,g,\nabla)$ is $\alpha$-Einstein, i.e., $		\accentset{\circ}{\operatorname{Ric}}^{(\alpha)}
(\partial_t,\partial_t)=	\lambda^{(\alpha)}g(\partial_t,\partial_t)$ and $	\accentset{\circ}{\operatorname{Ric}}^{(\alpha)}
(U,V)=	f^2\lambda^{(\alpha)}g_N(U,V)$. Using $g(\partial_t,\partial_t)=-1$ and Proposition~\ref{P1}, we obtain
\begin{align}\label{Z5}
	\lambda^{(\alpha)}
	=
	(n-1)
	\big[
	\frac{f''}{f}
	-(1+\alpha\nu)\frac{f'}{f}
	+\alpha\nu
	\big],
\end{align}
and
\begin{align}\label{Z6'}
	\operatorname{Ric}^{N(\alpha)}(U,V)
	=
	f^2
	\big[
	(n-2)\frac{f''}{f}
	+(n-2-n\alpha\nu)\frac{f'}{f}
	-(n-2)\left(\frac{f'}{f}\right)^2
	+n\alpha\nu-(n-2)
	\big]g_N(U,V).
\end{align}
By \eqref{Z6'}, there exists a smooth function $F:I\rightarrow\mathbb{R}$
such that
\[
F(t)
=
f^2
\bigg[
(n-2)\frac{f''}{f}
+
(n-2-n\alpha\nu)\frac{f'}{f}
-(n-2)\left(\frac{f'}{f}\right)^2
+n\alpha\nu-(n-2)
\bigg].
\]
The tensor $\operatorname{Ric}^{N(\alpha)}$ and the metric $g_N$
are defined on the fiber $N$ and are independent of the variable
$t$. Therefore, the coefficient $F(t)$ must be constant on $I$.
Denoting this constant by $\lambda_N^{(\alpha)}$, we obtain
\[
\operatorname{Ric}^{N(\alpha)}
=
\lambda_N^{(\alpha)}g_N.
\]
Hence we have the following theorem:

\begin{theorem}
	Let $(\mathcal M=I\times_f N,g,\nabla)$ be an
	$n$-dimensional GRW statistical spacetime endowed with the
	$\alpha$-SSNS connection $\accentset{\circ}{\nabla}^{(\alpha)}$.
	If $\mathcal M$ is $\alpha$-Einstein with respect to
	$\accentset{\circ}{\nabla}^{(\alpha)}$, then the fiber
	$(N,g_N,\nabla^{N(\alpha)})$ is $\alpha$-Einstein with respect to $\nabla^{N(\alpha)}$.
\end{theorem}
Consider the $\alpha$-Einstein condition on an $n$-dimensional GRW
statistical spacetime such that $n\geq3$, with
$
f(t)=e^{Ht}$ and $ \nu(t)=\nu_0,
$
where $H$ and $\nu_0\in\mathbb{R}$ are constants. Then,
$
\frac{f'}{f}=H$ and $
\frac{f''}{f}=H^2.
$

By (\ref{Z5}), the $\alpha$-Einstein constants $	\lambda^{(\alpha)}$ and $	\lambda_N^{(\alpha)}$ are given by
\begin{equation}
	\lambda^{(\alpha)}
	=
	(n-1)(H-1)(H-\alpha\nu_0),
	\label{eq10}
\end{equation}
and
\begin{equation}
	\lambda_N^{(\alpha)}
	=
	e^{2Ht}(H-1)
	\left(n-2-n\alpha\nu_0\right).
	\label{eq15}
\end{equation}

We now classify the solutions according to the possible values of $H$.

\subsection*{Case $H=0$}

Here $f(t)=1$, and the metric reduces to 
$
g=-dt^2+g_N.
$
  \eqref{eq10} and
\eqref{eq15} give
\[
\lambda^{(\alpha)}=(n-1)\alpha\nu_0,
\qquad
\lambda_N^{(\alpha)}=-(n-2-n\alpha\nu_0).
\]

\subsection*{Case $H=1$}

In this case $f(t)=e^t$, so the metric is
$
g=-dt^2+e^{2t}g_N.
$
We immediately obtain
\[
\lambda^{(\alpha)}=0,
\qquad
\lambda_N^{(\alpha)}=0.
\]

\subsection*{Case $H\neq0,1$}

In this case $f(t)=e^{Ht},$ so  the metric takes the form
$
g=-dt^2+e^{2Ht}g_N.
$
 Since $\lambda_N^{(\alpha)}$ is constant and
$e^{2Ht}$ is non-constant, \eqref{eq15}
implies
\[
\nu_0=\frac{n-2}{n\alpha},
\qquad \alpha\neq0.
\]
Under this condition, $\lambda_N^{(\alpha)}=0$ and
\[
\lambda^{(\alpha)}
=
(n-1)(H-1)(H-\frac{n-2}{n}).
\]

\begin{definition}\label{def12}
	A Lorentzian statistical manifold \((\mathcal M,g,\nabla)\)
	endowed with the \(\alpha\)-SSNS connection
	\(\accentset{\circ}{\nabla}^{(\alpha)}\) and a unit timelike vector
	field \(\xi\), is called an {\(\alpha\)-perfect fluid
		spacetime} if there exist smooth
	functions \(A^{(\alpha)}\) and \(B^{(\alpha)}\) on \(\mathcal M\)
	such that
	\begin{equation*}
		\accentset{\circ}{\operatorname{Ric}}^{(\alpha)}(X,Y)
		=
		A^{(\alpha)}g(X,Y)
		+
		B^{(\alpha)}\eta(X)\eta(Y),
		\end{equation*}
	for any $ X,Y\in\mathfrak X(\mathcal M)$ and \(\eta=g(\xi,\cdot)\).
\end{definition}

\begin{definition}
	Let \(\mu^{(\alpha)}\) and \(p^{(\alpha)}\) be smooth functions on
	\(\mathcal M\), representing, respectively, the \(\alpha\)-energy
	density and the \(\alpha\)-isotropic pressure. The
	{\(\alpha\)-energy--momentum tensor} is defined by
	\begin{equation}\label{eq17}
		\accentset{\circ}{\mathcal T}^{(\alpha)}(X,Y)
		=
		p^{(\alpha)}g(X,Y)
		+
		(\mu^{(\alpha)}+p^{(\alpha)})
		\eta(X)\eta(Y),
	\end{equation}
	where \(\eta(X)=g(\xi,X)\) and \(g(\xi,\xi)=-1\).
	If \(\mu^{(\alpha)}=-p^{(\alpha)}\), the tensor reduces to
	\(\accentset{\circ}{\mathcal T}^{(\alpha)}=-\mu^{(\alpha)}g\).
	This tensor is of cosmological-constant type when
	\(\mu^{(\alpha)}\) is constant. In particular, if
	\(\mu^{(\alpha)}=p^{(\alpha)}=0\), then the tensor vanishes,
	corresponding to the vacuum case.
\end{definition}

The \(\alpha\)-Einstein gravitational field equations associated with
the \(\alpha\)-SSNS connection of an \(\alpha\)-perfect fluid
spacetime are given by
\begin{equation}\label{eq20}
	\accentset{\circ}{\operatorname{Ric}}^{(\alpha)}
	+
	\Bigl(
	\Lambda^{(\alpha)}
	-\frac{1}{2}\accentset{\circ}{r}^{(\alpha)}
	\Bigr)g
	=
	\kappa\accentset{\circ}{\mathcal T}^{(\alpha)},
\end{equation}
where \(\kappa=8\pi G\) is the gravitational constant and
\(\Lambda^{(\alpha)}\in\mathbb R\) is the cosmological constant.

Substituting \eqref{eq17} into
\eqref{eq20}, we obtain
	\begin{align}\label{eq38}
		\accentset{\circ}{\operatorname{Ric}}^{(\alpha)}(X,Y)
		={}&
		\Bigl(
		\kappa p^{(\alpha)}
		+\frac{1}{2}\accentset{\circ}{r}^{(\alpha)}
		-\Lambda^{(\alpha)}
		\Bigr)g(X,Y)+
		\kappa(\mu^{(\alpha)}+p^{(\alpha)})
		\eta(X)\eta(Y).
	\end{align}
Assume throughout that \(n>2\). Taking the trace of
\eqref{eq38} with respect to \(g\), and using
\(g(\xi,\xi)=-1\), we obtain
\[
\accentset{\circ}{r}^{(\alpha)}
=
\frac{2}{n-2}
\Bigl[
n\Lambda^{(\alpha)}
+
\kappa\bigl(
\mu^{(\alpha)}-(n-1)p^{(\alpha)}
\bigr)
\Bigr].
\]
Consequently, \eqref{eq38} becomes
	\begin{align}\label{eq37}
		\accentset{\circ}{\operatorname{Ric}}^{(\alpha)}(X,Y)
		={}&
		\frac{1}{n-2}
		\Bigl[
		2\Lambda^{(\alpha)}
		+
		\kappa(\mu^{(\alpha)}-p^{(\alpha)})
		\Bigr]g(X,Y)
		+
		\kappa(\mu^{(\alpha)}+p^{(\alpha)})
		\eta(X)\eta(Y).
	\end{align}
Comparing \eqref{eq37} with
Definition~\ref{def12}, we obtain
\[
A^{(\alpha)}
=
\frac{1}{n-2}
\Bigl[
2\Lambda^{(\alpha)}
+
\kappa(\mu^{(\alpha)}-p^{(\alpha)})
\Bigr],
\qquad
B^{(\alpha)}
=
\kappa(\mu^{(\alpha)}+p^{(\alpha)}).
\]
In particular, if 
\(\mu^{(\alpha)}-p^{(\alpha)}\) depends only on the cosmological time
\(t\), then \(A^{(\alpha)}=A^{(\alpha)}(t)\).
Setting \(X=Y=\partial_t\) in \eqref{eq37}, we
obtain
\[
\accentset{\circ}{\operatorname{Ric}}^{(\alpha)}
(\partial_t,\partial_t)
=
-\frac{1}{n-2}
\Bigl[
2\Lambda^{(\alpha)}
-
\kappa\bigl(
(n-3)\mu^{(\alpha)}
+
(n-1)p^{(\alpha)}
\bigr)
\Bigr].
\]
Combining this equation with Proposition~\ref{P1}, we get
\begin{equation*}
	\begin{aligned}
		\frac{1}{n-2}
		\Bigl[
		2\Lambda^{(\alpha)}
		-
		\kappa\bigl(
		(n-3)\mu^{(\alpha)}
		+
		(n-1)p^{(\alpha)}
		\bigr)
		\Bigr]
		=
		(n-1)
		\Bigl[
		\frac{f''}{f}
		-
		(1+\alpha\nu)\frac{f'}{f}
		+
		\alpha\nu
		\Bigr].
	\end{aligned}
\end{equation*}
Similarly, for \(U,V\in\mathfrak X(N)\) using Proposition~\ref{P1},
we obtain
\begin{align*}
	\operatorname{Ric}^{N(\alpha)}(U,V)
	={}&f^2
	\Bigl[
	\frac{1}{n-2}
	\Bigl(
	2\Lambda^{(\alpha)}
	+
	\kappa(\mu^{(\alpha)}-p^{(\alpha)})
	\Bigr)
	-
	\frac{f''}{f}
\\
	&\quad
	+
	(2n-3-\alpha\nu)\frac{f'}{f}
	-
	(n-2)\Bigl(\frac{f'}{f}\Bigr)^{2}
	-
	(n-2-\alpha\nu)
	\Bigr]g_N(U,V).
	\nonumber
\end{align*}
The coefficient multiplying $g_N(U,V)$ in the above expression
depends only on $t$. Since $\operatorname{Ric}^{N(\alpha)}$ and
$g_N$ are tensors on the fiber $N$ and hence are independent of
$t$, the nondegeneracy of $g_N$ implies that this coefficient
must be constant. Consequently, the fiber is $\alpha$-Einstein,
as stated in the following theorem.
\begin{theorem}
	Let \((\mathcal M,g,\nabla)\) be an \(n\)-dimensional GRW statistical
	spacetime, where \(\mathcal M=I\times_f N\), endowed with the
	\(\alpha\)-SSNS connection \(\accentset{\circ}{\nabla}^{(\alpha)}\).
	Suppose that \(\mathcal M\) is an \(\alpha\)-perfect fluid spacetime
	satisfying the gravitational field equations
	\eqref{eq20}, and that
	\(\mu^{(\alpha)}-p^{(\alpha)}\) depends only on the cosmological
	time \(t\). Then the fiber \((N,g_N,\nabla^{N(\alpha)})\) is
	\(\alpha\)-Einstein; that is, there exists a constant
	\(\lambda_N^{(\alpha)}\in\mathbb R\) such that
$
	\operatorname{Ric}^{N(\alpha)}
	=
	\lambda_N^{(\alpha)}g_N.
$
\end{theorem}

Assume that \(\mathcal M\) is \(\alpha\)-Einstein, that is,
$
\accentset{\circ}{\operatorname{Ric}}^{(\alpha)}
=
\lambda^{(\alpha)}g,
$
where \(\lambda^{(\alpha)}\) is constant. Then
\eqref{eq20} reduces to
\[
\Bigl(
\lambda^{(\alpha)}
+
\Lambda^{(\alpha)}
-\frac{1}{2}\accentset{\circ}{r}^{(\alpha)}
\Bigr)g
=
\kappa\accentset{\circ}{\mathcal T}^{(\alpha)}.
\]
Since \(\accentset{\circ}{r}^{(\alpha)}=n\lambda^{(\alpha)}\), we
obtain
\begin{equation}\label{eq14}
	\accentset{\circ}{\mathcal T}^{(\alpha)}(X,Y)
	=
	C^{(\alpha)}g(X,Y),
\end{equation}
where
\[
C^{(\alpha)}
=
\frac{1}{\kappa}
\Bigl(
\Lambda^{(\alpha)}
-\frac{n-2}{2}\lambda^{(\alpha)}
\Bigr).
\]
Comparing \eqref{eq17} with
\eqref{eq14} and setting
\(X=Y=\partial_t\), we obtain
\begin{align*}
	\mu^{(\alpha)}
	&=
	\accentset{\circ}{\mathcal T}^{(\alpha)}
	(\partial_t,\partial_t)
	=
	C^{(\alpha)}g(\partial_t,\partial_t)
	=
	-C^{(\alpha)}
	=
	\frac{1}{\kappa}
	\Bigl(
	\frac{n-2}{2}\lambda^{(\alpha)}
	-
	\Lambda^{(\alpha)}
	\Bigr).
\end{align*}
Comparing the vertical components, we obtain
\[
p^{(\alpha)}=C^{(\alpha)}.
\]
Consequently,
\[
p^{(\alpha)}=-\mu^{(\alpha)}
=
\frac{1}{\kappa}
\Bigl(
\Lambda^{(\alpha)}
-\frac{n-2}{2}\lambda^{(\alpha)}
\Bigr).
\]
Since \(\lambda^{(\alpha)}\), \(\Lambda^{(\alpha)}\), and \(\kappa\)
are constants, both \(\mu^{(\alpha)}\) and \(p^{(\alpha)}\) are
constant. 

We summarize this observation as follows.

\begin{proposition}
	Let \((\mathcal M,g,\nabla)\) be an \(n\)-dimensional GRW statistical
	spacetime, where \(\mathcal M=I\times_f N\), endowed with the
	\(\alpha\)-SSNS connection \(\accentset{\circ}{\nabla}^{(\alpha)}\).
	Suppose that \(\mathcal M\) is \(\alpha\)-Einstein and satisfies the
	\(\alpha\)-Einstein gravitational field equations
	\eqref{eq20}. Then its \(\alpha\)-perfect-fluid
	description is of cosmological-constant type; more precisely,
	\[
	p^{(\alpha)}=-\mu^{(\alpha)},
	\]
	where both \(\mu^{(\alpha)}\) and \(p^{(\alpha)}\) are constant.
\end{proposition}

\begin{example}
	Let $\mathcal{M}=I\times_f S^2$ be the three-dimensional warped
	product manifold, where $I\subset\mathbb{R}$ is an open interval,
	$S^2$ is the unit sphere, and $f$ is a smooth positive
	function on $I$. The metric is
	\[
	g=-dt^2+f^2(t)(d\theta^2+\sin^2\theta\,d\varphi^2).
	\]
	We take
	$
	\xi=\partial_t
	$ and $
	\eta=g(\,\cdot\,,\xi)=-dt,
	$
	so that $\eta(\partial_t)=-1$ and
	$\eta(\partial_\theta)=\eta(\partial_\varphi)=0$. Define the symmetric difference tensor $K$ on $\mathcal{M}$ by
	\[
	K(\partial_t,\partial_t)=\nu(t)\,\partial_t,
	\qquad
	K(\partial_t,U)=K(U,\partial_t)=0,
	\qquad
	K(U,V)=0,
	\]
	for $U,V$ tangent to $S^2$. The cubic tensor is totally symmetric,
	with $(\nabla_{\partial_t}g)(\partial_t,\partial_t)=2\nu(t)$, so
	$\nabla=\nabla^g+K$ is a statistical connection. For $\alpha\in\mathbb{R}$, the
	$\alpha$-SSNS connection is
	\[
	{
		\accentset{\circ}{\Gamma}^{(\alpha)k}_{\ \ \ ij}
		=
		\Gamma^{(\alpha)k}_{\ \ \ ij}
		+
		\eta_j\delta^k_i
		-
		g_{ij}\xi^k.
	}
	\]
	Hence, the non-zero
	coefficients are
	\[
	\begin{aligned}
		\accentset{\circ}{\Gamma}^{(\alpha)t}_{\ \ \ tt}&=\alpha\nu,
		&
		\accentset{\circ}{\Gamma}^{(\alpha)t}_{\ \ \ \theta\theta}&=(\frac{f'}{f}-1)f^2,
		&
		\accentset{\circ}{\Gamma}^{(\alpha)t}_{\ \ \ \varphi\varphi}&=(\frac{f'}{f}-1)f^2\sin^2\theta,\\
		\accentset{\circ}{\Gamma}^{(\alpha)\theta}_{\ \ \ t\theta}&=\frac{f'}{f},
		&
		\accentset{\circ}{\Gamma}^{(\alpha)\theta}_{\ \ \ \theta t}&=\frac{f'}{f}-1,
		&
		\accentset{\circ}{\Gamma}^{(\alpha)\varphi}_{\ \ \ t\varphi}&=\frac{f'}{f},
		\\
		\accentset{\circ}{\Gamma}^{(\alpha)\theta}_{\ \ \ \varphi\varphi}&=-\sin\theta\cos\theta,
		&
		\accentset{\circ}{\Gamma}^{(\alpha)\varphi}_{\ \ \ \theta\varphi}
		&=\accentset{\circ}{\Gamma}^{(\alpha)\varphi}_{\ \ \ \varphi\theta}=\cot\theta,& \accentset{\circ}{\Gamma}^{(\alpha)\varphi}_{\ \ \ \varphi t}&=\frac{f'}{f}-1.
	\end{aligned}
	\]
	So, the connection is semi-symmetric with non-zero torsion components
	$\accentset{\circ}{T}^{(\alpha)\theta}_{\ \ \ t\theta}=1$
	and $\accentset{\circ}{T}^{(\alpha)\varphi}_{\ \ \ t\varphi}=1$.
	Moreover, $\accentset{\circ}{\nabla}^{(\alpha)} g
	=
	\alpha \,\nabla g.$
	A direct computation gives
	\begin{align}
		\accentset{\circ}{\operatorname{Ric}}^{(\alpha)}_{tt}
		&=
		-2\left[\frac{f''}{f}-(1+\alpha\nu)\frac{f'}{f}+\alpha\nu\right],
		\label{eq33}\\
		\accentset{\circ}{\operatorname{Ric}}^{(\alpha)}_{\theta\theta}
		&=
		1+f^2\left[\frac{f''}{f}+(\alpha\nu-3)\frac{f'}{f}
		+\left(\frac{f'}{f}\right)^2+1-\alpha\nu\right],
		\label{eq34}\\
		\accentset{\circ}{\operatorname{Ric}}^{(\alpha)}_{\varphi\varphi}
		&=
		\sin^2\theta\,\accentset{\circ}{\operatorname{Ric}}^{(\alpha)}_{\theta\theta},
		\label{eq35}
	\end{align}
	and the scalar curvature satisfies
	\[
	\accentset{\circ}{r}^{(\alpha)}
	=
	\frac{2}{f^2}
	+4\frac{f''}{f}
	+2\left(\frac{f'}{f}\right)^2
	-8\frac{f'}{f}
	+2.
	\]
	For $f(t)=e^{Ht}$ and $\nu(t)=\nu_0$ with $H,\nu_0\in\mathbb{R}$
	real constants, \eqref{eq33}--\eqref{eq35} become
	\begin{align}
		\accentset{\circ}{\operatorname{Ric}}^{(\alpha)}_{tt}
		&=
		-2(H-1)(H-\alpha\nu_0),
		\label{eq30}\\
		\accentset{\circ}{\operatorname{Ric}}^{(\alpha)}_{\theta\theta}
		&=
		1+e^{2Ht}(H-1)(2H+\alpha\nu_0-1),
		\label{eq31}\\
		\accentset{\circ}{\operatorname{Ric}}^{(\alpha)}_{\varphi\varphi}
		&=
		\sin^2\theta\left[1+e^{2Ht}(H-1)(2H+\alpha\nu_0-1)\right],
		\label{eq32}
	\end{align}
	and the scalar curvature reduces to
	\[
	\accentset{\circ}{r}^{(\alpha)}
	=
	2e^{-2Ht}+2(H-1)(3H-1).
	\]
 From
\eqref{eq30}, the $\alpha$-Einstein condition
	$\accentset{\circ}{\operatorname{Ric}}^{(\alpha)}=\lambda^{(\alpha)}g$
	with $\lambda^{(\alpha)}\in\mathbb{R}$ gives
	$\lambda^{(\alpha)}=2(H-1)(H-\alpha\nu_0)$, while
	\eqref{eq31} requires
	$e^{-2Ht}+(H-1)(2H+\alpha\nu_0-1)=2(H-1)(H-\alpha\nu_0)$. For $H\neq0$ this cannot hold
	on an interval, so $H=0$ and the identity reduces to $2-\alpha\nu_0=2\alpha\nu_0$, that
	is, $\alpha\nu_0=\frac{2}{3}$. Hence the connection is $\alpha$-Einstein precisely when
$
	H=0$ and $
	\alpha\nu_0=\frac{2}{3},
$
	in which case $f\equiv1$,
	$\accentset{\circ}{\operatorname{Ric}}^{(\alpha)}=\frac{4}{3} g$, and
	$\accentset{\circ}{r}^{(\alpha)}=4$. 	If, in addition, the field equations \eqref{eq20}
	hold, then 	\eqref{eq17} and \eqref{eq14} together with $n=3$ and
	$\lambda^{(\alpha)}=\frac{4}{3}$, yield
	\[
	p^{(\alpha)}
	=
	-\mu^{(\alpha)}
	=
	\frac{1}{\kappa}
	\left(
	\Lambda^{(\alpha)}-\frac{2}{3}
	\right).
	\]
	In particular, for $\Lambda^{(\alpha)}=\frac{2}{3}$ we obtain
	$\mu^{(\alpha)}=p^{(\alpha)}=0$, i.e., the vacuum case.
\end{example}

\end{document}